\documentclass[aps,prx,reprint,superscriptaddress,longbibliography,floatfix,nofootinbib]{revtex4-2}

\usepackage[T1]{fontenc}
\usepackage{amsmath,amssymb,mathtools,bm,array}
\usepackage{graphicx}
\usepackage{algorithm}
\usepackage{algpseudocode}
\usepackage{xcolor}
\usepackage{tikz}
\usetikzlibrary{calc,arrows.meta,positioning,decorations.pathreplacing,shapes.geometric}
\usepackage[most]{tcolorbox}
\usepackage[colorlinks=true,linkcolor=blue!50!black,citecolor=blue!50!black,urlcolor=blue!50!black]{hyperref}

\newif\ifshowdraftnotes
\showdraftnotesfalse
\ifshowdraftnotes
  \newcommand{\todo}[1]{\textcolor{red!70!black}{[\textbf{TODO:} #1]}}
  \newcommand{\authornote}[1]{\textcolor{blue!60!black}{[\textbf{Note:} #1]}}
  \newtcolorbox{placeholderbox}[1]{breakable,enhanced,colback=red!3!white,colframe=red!60!black,
    boxrule=0.6pt,arc=2pt,left=4pt,right=4pt,top=3pt,bottom=3pt,
    fonttitle=\bfseries\small,title={Placeholder: #1},fontupper=\small}
\else
  \newcommand{\todo}[1]{}
  \newcommand{\authornote}[1]{}
  
\fi

\newcommand{\F}{\mathbb F_2}
\newcommand{\Z}{\mathbb Z}
\newcommand{\hx}{\hat x}
\newcommand{\hy}{\hat y}

\newcommand{\ket}[1]{\lvert #1\rangle}

\newcommand{\braket}[2]{\langle #1\vert #2\rangle}
\newcommand{\Tr}{\operatorname{Tr}}

\newcommand{\ler}{p_{\mathrm{L}}}
\newcommand{\Ic}{I_c}
\newcommand{\E}{\mathbb E}

\definecolor{tensorblue}{RGB}{38,84,150}
\definecolor{errororange}{RGB}{214,110,30}
\definecolor{stringred}{RGB}{186,40,48}
\definecolor{treeone}{RGB}{38,84,150}
\definecolor{treetwo}{RGB}{0,128,110}
\definecolor{qubitA}{RGB}{0,128,110}
\definecolor{qubitB}{RGB}{128,58,168}

\newcommand{\ketsp}{0.22}
\newcommand{\ketqr}{0.75pt}%
\newcommand{\ketvr}{0.6pt}%
\newcommand{\ketwire}{0.32pt}%
\newcommand{\ketlattice}{\useasboundingbox (-0.6,-0.6) rectangle (3.6,3.6);
  \foreach \k in {0,...,3} {\draw[black!22,line width=0.18pt] (\k,-0.6)--(\k,3.6) (-0.6,\k)--(3.6,\k);}}
\newcommand{\toricket}[4]{\left\lvert\,\vcenter{\hbox{\begin{tikzpicture}[x=\ketsp cm,y=\ketsp cm]
  \ketlattice
  \draw[stringred,line width=0.28pt,dash pattern=on 0.9pt off 0.6pt,rounded corners=0.8pt] #4;
  \foreach \x/\y in {#1} {\draw[black,line width=\ketwire] (\x-0.5,\y)--(\x+0.5,\y) (\x,\y-0.5)--(\x,\y+0.5);}
  \foreach \x/\y in {#1} {%
    \filldraw[qubitA,fill=white,line width=0.2pt] (\x-0.5,\y) circle (\ketqr-0.1pt) (\x+0.5,\y) circle (\ketqr-0.1pt);
    \filldraw[qubitB,fill=white,line width=0.2pt] (\x,\y-0.5) circle (\ketqr-0.1pt) (\x,\y+0.5) circle (\ketqr-0.1pt);}
  \foreach \x/\y in {#2} {\fill[qubitA] (\x,\y) circle (\ketqr);}
  \foreach \x/\y in {#3} {\fill[qubitB] (\x,\y) circle (\ketqr);}
  \foreach \x/\y in {#1} {\fill[black] (\x,\y) circle (\ketvr);}
\end{tikzpicture}}}\,\right\rangle}
\newcommand{\kett}{0.3}
\newcommand{\colorket}[3]{\left\lvert\,\vcenter{\hbox{\begin{tikzpicture}[x=\ketsp cm,y=\ketsp cm]
  \ketlattice
  \foreach \x/\y in {#1} {%
    \draw[qubitA,line width=0.2pt] (\x,\y)--(\x-0.4,\y) (\x+\kett,\y)--(\x+0.6,\y) (\x+\kett,\y+\kett)--(\x+0.6,\y+1);
    \draw[qubitB,line width=0.2pt] (\x,\y)--(\x,\y-0.4) (\x,\y+\kett)--(\x,\y+0.6) (\x+\kett,\y+\kett)--(\x+1,\y+0.6);
    \draw[black,line width=\ketwire] (\x,\y+\kett)--(\x,\y)--(\x+\kett,\y)--(\x+\kett,\y+\kett);}
  \foreach \x/\y in {#1} {%
    \filldraw[qubitA,fill=white,line width=0.2pt] (\x-0.4,\y) circle (\ketqr-0.1pt) (\x+0.6,\y) circle (\ketqr-0.1pt) (\x+0.6,\y+1) circle (\ketqr-0.1pt);
    \filldraw[qubitB,fill=white,line width=0.2pt] (\x,\y-0.4) circle (\ketqr-0.1pt) (\x,\y+0.6) circle (\ketqr-0.1pt) (\x+1,\y+0.6) circle (\ketqr-0.1pt);}
  \foreach \x/\y in {#2} {\fill[qubitA] (\x-0.4,\y) circle (\ketqr);}
  \foreach \x/\y in {#3} {\fill[qubitB] (\x,\y-0.4) circle (\ketqr);}
  \foreach \x/\y in {#1} {\foreach \dx/\dy in {0/0,\kett/0,0/\kett,\kett/\kett} {\fill[black] (\x+\dx,\y+\dy) circle (\ketvr);}}
\end{tikzpicture}}}\,\right\rangle}

\newcommand{\legX}[3]{\node[stringred,inner sep=0pt,fill=white] at #1 {$\bm\times$};\node[stringred,#2=1.5pt] at #1 {#3};}
\newcommand{\tensorpic}[1]{\vcenter{\hbox{\begin{tikzpicture}[font=\scriptsize]
  \draw[black!85,line width=0.7pt] (-0.75,0)--(0.75,0) (0,-0.75)--(0,0.75);
  \draw[gray!70!black,line width=0.6pt] (0,0)--(0.5,-0.5);
  \node[gray!70!black,anchor=north west,inner sep=1pt] at (0.47,-0.47) {$a,b$};
  \draw[tensorblue,thick,rounded corners=2pt,fill=tensorblue!12] (-0.25,-0.25) rectangle (0.25,0.25);
  \node at (0,0) {$T$};
  #1
\end{tikzpicture}}}}
\newcommand{\toruspic}[1]{\vcenter{\hbox{\begin{tikzpicture}[x=0.23cm,y=0.23cm,font=\scriptsize]
  \foreach \i in {1,...,7} {\draw[black!25,line width=0.3pt] (\i,0)--(\i,5);}
  \foreach \j in {1,...,4} {\draw[black!25,line width=0.3pt] (0,\j)--(8,\j);}
  \draw[black!60,line width=0.6pt] (0,0) rectangle (8,5);
  #1
\end{tikzpicture}}}}

\newcommand{\figureorbox}[4]{%
  \IfFileExists{#1}{\includegraphics[width=#2]{#1}}%
  {\fbox{\parbox[c][#3][c]{\dimexpr #2-8pt\relax}{\centering\footnotesize\textcolor{red!60!black}{\textbf{placeholder}}\\[2pt] #4}}}}

\begin{document}

\title{From Steiner trees to exact maximum-likelihood decoding of the gross code:\\ an explicit PEPS representation of bivariate bicycle codes and its applications}

\author{Chao Xu}
\thanks{These authors contributed equally to this work.}
\affiliation{Chen-Ning Yang Institute for Advanced Study, Tsinghua University, Beijing 100084, China}
\affiliation{Beijing Key Laboratory of Cold Atom Quantum Computation, Tsinghua University, Beijing 100084, China}
\author{Mingxin He}
\thanks{These authors contributed equally to this work.}
\affiliation{Chen-Ning Yang Institute for Advanced Study, Tsinghua University, Beijing 100084, China}
\affiliation{Beijing Key Laboratory of Cold Atom Quantum Computation, Tsinghua University, Beijing 100084, China}
\author{Yifei Wang}
\affiliation{Chen-Ning Yang Institute for Advanced Study, Tsinghua University, Beijing 100084, China}
\affiliation{Beijing Key Laboratory of Cold Atom Quantum Computation, Tsinghua University, Beijing 100084, China}
\author{Yingfei Gu}
\email{guyingfei@tsinghua.edu.cn}
\affiliation{Chen-Ning Yang Institute for Advanced Study, Tsinghua University, Beijing 100084, China}
\affiliation{Beijing Key Laboratory of Cold Atom Quantum Computation, Tsinghua University, Beijing 100084, China}
\date{December 3, 2026}

\begin{abstract}
The code states of a topological quantum code can be written as a tensor network on its Tanner graph.
For the toric code, this network is already a projected entangled-pair state (PEPS), with one tensor per unit cell that is joined only to its nearest neighbors.
For bivariate bicycle (BB) codes, candidates for quantum memories with a high encoding rate, it is not, because their checks reach several cells away.
Here we construct an explicit PEPS, the Steiner PEPS, for the logical computational basis states of every BB code.
Its tensor is read off from the two polynomials that define the code and is the same on every torus; for the $[[144,12,12]]$ gross code, its bond dimension is $8$, the smallest that the entanglement of the code state allows on large tori.
With bonds this small, a transfer matrix contracts the PEPS exactly, and maximum-likelihood decoding gives the optimal logical error rate of the gross code under bit-flip noise, a ground truth for practical decoders.
Relations among the checks are dual to the anyon charges of the code and become virtual symmetries of the tensor and of the transfer matrix as well.
This reduces the cost of the decoding.
The same contraction applies to coherent errors.
Moreover, the PEPS construction extends to topological Calderbank--Shor--Steane codes in any dimension.
\end{abstract}

\maketitle

\section{Introduction}
\label{sec:intro}

Tensor networks have become a useful tool in quantum error correction (QEC).
They are used to represent code states~\cite{Verstraete2006}, to construct new codes~\cite{Cao2022,Farrelly2021} and to decode, by computing the probability of each logical class for maximum-likelihood decoding (MLD)~\cite{Ferris2014,Bravyi2014}.
The tensor network of a given code usually follows its Tanner graph, which links each check to its qubits~\cite{Kissinger2022}.
This construction works for every Calderbank--Shor--Steane (CSS) code~\cite{CalderbankShor1996,Steane1996}, but topological codes have more structure to exploit.
Their checks are local on a lattice, so their code states admit a tensor network on the same lattice, a projected entangled-pair state (PEPS)~\cite{Verstraete2004}.
A PEPS places one tensor on each site of the lattice and joins it to the tensors of the neighboring sites through virtual legs.
Two properties make this form useful: the symmetries of the tensor on its virtual legs describe the anyons~\cite{Schuch2010,Sahinoglu2021,Bultinck2017}, and, because all bonds are local, the network can be contracted row by row with a transfer matrix~\cite{Schuch2013}.

\begin{figure}[t]
\centering
\includegraphics{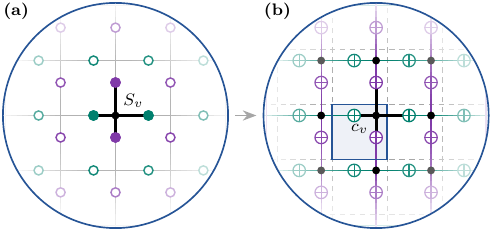}
\caption{The toric code state as a PEPS.
(a) The $X$ check $S_v$ and its four qubits (filled), with $a$ qubits (green) on horizontal edges and $b$ qubits (purple) on vertical edges.
(b) The network of Eq.~\eqref{eq:toricstate}, with copy tensors (dots) and parity tensors ($\oplus$); thick lines carry the selector $c_v$, and dashed lines are the cell boundaries, with cell $v$ shaded.}
\label{fig:toric}
\end{figure}

For the toric code~\cite{Kitaev2003}, the tensor network on the Tanner graph is already a PEPS.
Its qubits sit on the edges of the square lattice, with an $X$ check $S_v$ at each vertex $v$ [Fig.~\ref{fig:toric}(a)] and a $Z$ check on each plaquette.
The state $\ket{0\cdots0}$ already satisfies every $Z$ check, so projecting it onto $S_v=+1$ at every vertex gives the code state $\ket{\psi_0}=\ket{\bar0\bar0}$,
\begin{equation}
\begin{split}
\ket{\psi_0}&\propto\prod_v(1+S_v)\ket{0\cdots0}=\sum_c\prod_vS_v^{c_v}\ket{0\cdots0}\\
&=\toricket{}{}{}{}
+\toricket{1/2}{0.5/2,1.5/2}{1/1.5,1/2.5}{(0.5,1.5) rectangle (1.5,2.5)}
+\toricket{1/2,2/2}{0.5/2,2.5/2}{1/1.5,1/2.5,2/1.5,2/2.5}{(0.5,1.5) rectangle (2.5,2.5)}+\cdots.
\end{split}
\label{eq:toricstate}
\end{equation}
The sum runs over one classical bit $c_v$ per vertex, which records whether $S_v$ is applied and which we call the \emph{selector} of $v$.
Each qubit then holds the parity of the selectors at the two ends of its edge.
The second line shows the terms with no, one and two selectors $c_v=1$; their star operators are drawn black, and their qubits are filled if they are flipped and open otherwise.
The flipped qubits form closed loops on the dual lattice (dashed red), the boundaries of the regions with $c_v=1$, so the sum is the familiar condensate of closed loops.
As a tensor network, a copy tensor at each vertex sends $c_v$ to its four edges, and a parity tensor on each edge sets the qubit [Fig.~\ref{fig:toric}(b)].
Grouping each vertex with the qubits on the edges to its left and below it into a cell (shaded in Fig.~\ref{fig:toric}) turns this network into a PEPS with one tensor per cell and bond dimension $2$.

The toric code, however, encodes only two logical qubits regardless of system size, which limits its practical use for QEC.
Bivariate bicycle (BB) codes~\cite{Bravyi2024}, such as the $[[144,12,12]]$ gross code, achieve a higher encoding rate.
They live on the same torus with the same two qubits per cell, but each check acts on six qubits, some of them several cells away.
The expansion of Eq.~\eqref{eq:toricstate} still gives a tensor network on the Tanner graph, but its bonds now join cells that are not neighbors, so it is no longer a PEPS.
Routing each bond through the cells in between makes the network local, but at a high price: for the gross code, six bonds then cross every side of a cell, which amounts to a bond dimension of $2^6=64$.
Yet the entanglement of the code state requires only a bond dimension of $8$ on large tori.

In this paper, we construct an explicit PEPS for the code state $\ket{\psi_0}=\ket{\bar0}^{\otimes k}$ of every BB code, with a single tensor that is read off from the two polynomials defining the code and is the same on every torus.
Our key observation is that the selector of a check is a classical bit and can be copied, so a single tree whose edges join neighboring unit cells can carry it to all the qubits of the check.
Each edge of the tree adds one bit to a bond, so the smallest tensor of this construction comes from the shortest such tree, a rectilinear Steiner tree~\cite{Hanan1966}.
We refer to the resulting PEPS as the \emph{Steiner PEPS} of the code.
For the gross code, its tensor has bond dimension $8$, the smallest that the entanglement of the code state allows.
The construction extends to any CSS code with local checks on a lattice, in any dimension, although without translation invariance the tensor varies from cell to cell.

The virtual symmetries of the Steiner PEPS follow from the code by linear algebra.
A set of checks whose product is the identity is a relation among the checks, and toggling the selectors of these checks leaves the state unchanged.
On the virtual legs, which carry copies of the selectors, this change acts as a symmetry of the tensor.
The relations are dual to the anyon charges of the code: a closed loop of the symmetry measures the charge that it encloses, and a string that winds around the torus acts as a logical operator.

As an application, we carry out exact MLD of the $[[144,12,12]]$ gross code under code-capacity bit-flip noise.
MLD returns the most probable logical class given the syndrome and thereby sets the benchmark for practical decoders.
The probability of a class, however, is a sum over exponentially many errors and is \#P-hard to compute in general~\cite{Iyer2015}; for BB codes, it has been approximated~\cite{Leverrier2026,Liu2026} but computed exactly only up to the $[[72,12,6]]$ code~\cite{Krishnamoorthy2026}.
Up to a constant, this sum is the overlap of the code state with a product state set by the noise~\cite{VandenNest2007}, which the transfer matrix of the Steiner PEPS contracts exactly at a cost exponential only in the short side of the torus.
The noise acts only on the physical legs, so the virtual symmetries survive for every syndrome, and their strings block-diagonalize the transfer matrix into sectors of fixed anyon flux.
For the gross code, the block diagonalization reduces the cost by a factor of $2^{12}$.
The resulting optimal logical error rates serve as a benchmark for belief propagation with ordered-statistics decoding (BP+OSD)~\cite{Panteleev2021,Roffe2020}, and, as a check, the same method reproduces the known threshold of the color code~\cite{Bombin2006,Katzgraber2009}.

The same contraction reaches beyond this setting.
It gives the class amplitudes under coherent errors, for which we find that the Pauli twirl predicts the fidelity of MLD on the gross code to within about $0.01$ for $p$ between $0.04$ and $0.10$.
Contracted approximately with a boundary matrix product state, the Steiner PEPS also decodes a distance-$31$ color code with roughly four to five times less computing time than the tensor network on the Tanner graph at comparable accuracy.

The paper is organized as follows.
Section~\ref{sec:codes} introduces BB codes and their code states.
Section~\ref{sec:peps} constructs the Steiner PEPS, derives its virtual symmetries and their duality with the anyon charges, and extends the construction to other codes.
Section~\ref{sec:decoder} formulates MLD as a contraction of the Steiner PEPS, block-diagonalizes the transfer matrix, and presents the numerical results, including coherent errors and approximate contraction.
Section~\ref{sec:outlook} discusses limitations and extensions.
The code and data of this paper are publicly available~\cite{RepoNotes}.

\section{Bivariate bicycle codes and their code states}
\label{sec:codes}

We describe BB codes by modules over the Laurent polynomial ring $R=\F[x^{\pm1},y^{\pm1}]$~\cite{Haah2013}.
The monomial $\tau_v=x^{v_x}y^{v_y}$ stands for the cell $v=(v_x,v_y)$ of the square lattice.
An element of $R$ is a finite sum $f=\sum_tf_t\,\tau_t$, whereas an assignment of bits $c_v$ to all cells is a formal sum $c=\sum_vc_v\,\tau_v$, which may have infinitely many nonzero terms.
Multiplying by $\tau_u$ translates by $u$, $(\tau_uc)_v=c_{v-u}$, so that $(fc)_v=\sum_tf_t\,c_{v-t}$.
The cells with coefficient one form the \emph{support} of $f$ or $c$, and we write $\hx$ and $\hy$ for the unit vectors along $x$ and $y$.
Each cell holds an $a$ and a $b$ qubit.
A BB code is fixed by two polynomials $f,g\in R$~\cite{Bravyi2024} through two $R$-linear maps,
\begin{equation}
\begin{gathered}
R\xrightarrow{\;H_X^\dagger\;}{\color{qubitA}R}\oplus{\color{qubitB}R}\xrightarrow{\;H_Z\;}R,\\[2pt]
H_X^\dagger=\begin{pmatrix}f\\ g\end{pmatrix},\qquad H_Z=\begin{pmatrix}g&f\end{pmatrix},
\end{gathered}
\label{eq:complex}
\end{equation}
where $\dagger$ is the transpose with the antipode $x\mapsto x^{-1}$, $y\mapsto y^{-1}$ applied to every entry.
A configuration of the qubits is a pair $e=(e_a,e_b)$, and $X^e$ applies $X$ to its support.
The $X$ check at $v$ is $S_v=X^{H_X^\dagger\tau_v}$, which acts on the $a$ qubits of the cells $v+t$ with $f_t=1$ and on the $b$ qubits of those with $g_t=1$, and the $Z$ check at $v$ returns the parity $(H_Ze)_v$.
The two kinds of checks commute because $H_ZH_X^\dagger=gf+fg=0$.
On a torus of $L_x\times L_y$ cells, with $n=2L_xL_y$ qubits, the same maps act on the quotient $R_L=R/(x^{L_x}-1,\,y^{L_y}-1)$, in which $x^{L_x}=y^{L_y}=1$ and every assignment of bits to the cells is a polynomial.
On this torus, the code encodes $k=\dim_{\F}(\ker H_Z/\operatorname{im}H_X^\dagger)$ logical qubits.
For example, the toric code of Fig.~\ref{fig:toric} is the BB code with $f=1+x$ and $g=1+y$, in which the $a$ qubit of a cell sits on the edge to the left of its vertex and the $b$ qubit on the edge below.

Two further BB codes serve as examples.
The color code~\cite{Bombin2006} on the honeycomb lattice (the $6.6.6$ color code), with one hexagon and two qubits per cell and an $X$ and a $Z$ check on every hexagon, has
\begin{equation}
f=1+x+xy,\qquad g=1+y+xy.
\label{eq:color}
\end{equation}
On the $L\times L$ torus, it encodes $k=4$ logical qubits when $L$ is a multiple of three.
The gross code~\cite{Bravyi2024}, on which our results focus, has
\begin{equation}
f=x^3+y+y^2,\qquad g=y^3+x+x^2,
\label{eq:gross}
\end{equation}
so its checks reach up to three cells away.
It is the $[[144,12,12]]$ code on the $12\times6$ torus; on the $6\times6$ and $9\times6$ tori, the same polynomials give the $[[72,12,6]]$ and $[[108,8,10]]$ codes.

For any BB code on the torus, projecting $\ket{0\cdots0}$ onto the common $+1$ eigenspace of all $X$ checks gives the logical state $\ket{\psi_0}=\ket{\bar0}^{\otimes k}$,
\begin{equation}
\ket{\psi_0}\propto\prod_v\bigl(1+S_v\bigr)\ket{0\cdots0}=\sum_{c\in R_L}\ket{H_X^\dagger c}.
\label{eq:psi0}
\end{equation}
Each term is labeled by a \emph{selector field} $c$, which gives every cell $v$ its selector $c_v$, and the selected checks together apply $X$ to $H_X^\dagger c$.
Choosing a basis $[\ell^{(1)}],\dots,[\ell^{(k)}]$ of $\ker H_Z/\operatorname{im}H_X^\dagger$ and setting $\ell_h=\sum_jh_j\ell^{(j)}$ for $h\in\F^k$, we obtain the basis $\ket{\psi_h}=X^{\ell_h}\ket{\psi_0}$ of the code space.

\section{Steiner PEPS of the code state}
\label{sec:peps}

We construct a PEPS for the code state $\ket{\psi_0}$ of Eq.~\eqref{eq:psi0}, with the same tensor $T^{ab}_{LRDU}$ in every cell.
The physical indices $a,b$ label the two qubits of the cell, and the virtual indices $L,R,D,U$ connect the tensor to its four neighbors.
The construction has two steps.
\begin{enumerate}\renewcommand{\labelenumi}{(\roman{enumi})}\setlength{\itemsep}{2pt}\setlength{\parsep}{0pt}
\item Find a rectilinear Steiner tree, a shortest tree whose edges join neighboring cells and that connects the cells of the supports of $f$ and $g$.
The check at $v$ carries its selector $c_v$ to its qubits along the translate of this tree by $v$.
\item Cut the trees along the cell boundaries and pass from the trees to the cells.
Cell $v$ holds the vertex $t$ of the tree of the check at $v-t$, with one bit $\alpha_t=c_{v-t}$.
A horizontal edge from $t$ to $t+\hx$ gives a right leg that carries $\alpha_t$ and a left leg that carries $\alpha_{t+\hx}$, and a vertical edge from $t$ to $t+\hy$ gives an upper leg with $\alpha_t$ and a lower leg with $\alpha_{t+\hy}$.
The physical legs are the parities $a=\sum_tf_t\alpha_t=(fc)_v$ and $b=\sum_tg_t\alpha_t=(gc)_v$.
\end{enumerate}
The tensor is one if its indices obey these conditions and zero otherwise.
Section~\ref{sec:construction} carries out these steps, first for the color code and then for the gross code.
Section~\ref{sec:symmetries} derives the virtual symmetries of the tensor from the code symmetries, the solutions $\lambda$ of $H_X^\dagger\lambda=0$, by linear algebra over $\F$, with no numerical search.
On a torus, their strings (Sec.~\ref{sec:strings}) block-diagonalize the transfer matrix of the PEPS, which reduces the cost of the exact decoding of Sec.~\ref{sec:decoder}.
Section~\ref{sec:othercodes} extends the construction to other CSS codes with local checks.

\subsection{Construction from a Steiner tree}
\label{sec:construction}

\begin{figure}[t]
\centering
\includegraphics{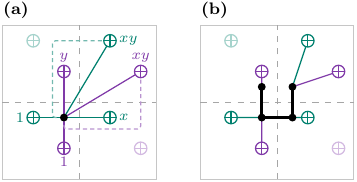}
\caption{Step (i) for the color code. (a) The Tanner-graph network of the check at the origin, with its qubits labeled by the monomials of $f$ ($a$, green) and $g$ ($b$, purple); colored dashes route the two diagonal links through the cells in between. (b) The Steiner tree that replaces these links. Gray dashed lines are the cell boundaries.}
\label{fig:step1}
\end{figure}

The code state of Eq.~\eqref{eq:psi0} is already a tensor network, on the Tanner graph of the code~\cite{Kissinger2022}.
Figure~\ref{fig:step1}(a) shows it for the color code, Eq.~\eqref{eq:color}.
The check at $v$ is a copy tensor (dot), whose links all carry its selector $c_v$.
Each qubit is a parity tensor ($\oplus$), which sets the qubit to the sum, modulo two, of the selectors that reach it, $(fc)_v=\sum_tf_t\,c_{v-t}$ for the $a$ qubit of cell $v$ and $(gc)_v$ for its $b$ qubit.
Every check has the same links, shifted to its own cell, and contracting the links sums over the selectors and gives back Eq.~\eqref{eq:psi0}.
For the toric code, every link stays within a cell or joins two neighboring cells, so this network is already the PEPS of Fig.~\ref{fig:toric}.
For the color code it is not: two links reach the cell diagonally above the check's own, whereas the bonds of a PEPS join only cells that share a side.

Routing each link through the cells in between makes the network local [dashed in Fig.~\ref{fig:step1}(a)], but each link still contributes one bit to every bond that it crosses, and three links of every check cross the boundary to its right and three the boundary above it.
The selector of a check, however, is a classical bit and can be copied, so in step (i) a single tree of copy tensors that runs from cell to cell can carry it to all the qubits of the check without changing the state [Fig.~\ref{fig:step1}(b)].
The wires of the tree, drawn in black, pass $c_v$ from each copy to the next, and every qubit is linked to the copy in its own cell.
Each wire contributes one bit to the bond that it crosses, so the smallest tensor comes from the shortest such tree, a rectilinear Steiner tree.
For the check at the origin, the cells to connect form the supports of $f$ and $g$, and a shortest tree can be found on the finite grid of lines through these cells~\cite{Hanan1966}.
For the color code, these supports are the four corners $t$ of the unit square, and a shortest tree runs along its bottom, left and right sides.
Drawn with these trees in place of the stars of Eq.~\eqref{eq:toricstate}, the code state of the color code reads
\begin{equation}
\begin{split}
\ket{\psi_0}&\propto\sum_c\ket{H_X^\dagger c}\\
&=\colorket{}{}{}+\colorket{1/1}{1/1,2/1,2/2}{1/1,1/2,2/2}+\colorket{1/1,2/1}{1/1,2/2,3/1,3/2}{1/1,1/2,2/1,3/2}+\cdots.
\end{split}
\label{eq:colorstate}
\end{equation}

\begin{figure}[t]
\centering
\includegraphics{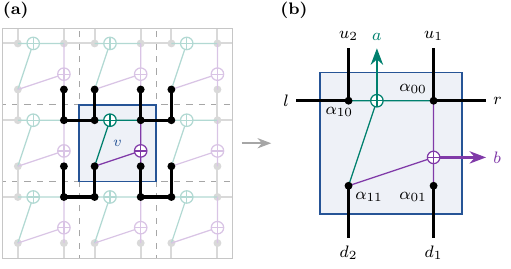}
\caption{Step (ii) for the color code. (a) The trees of all checks; the four that pass through cell $v$ (blue) and the qubits of $v$ are drawn dark, the others pale. (b) Cell $v$ cut out along its boundaries: the tensor of Eq.~\eqref{eq:tensorcolor}.}
\label{fig:step2}
\end{figure}

Every check has the same tree, shifted to its own cell [Fig.~\ref{fig:step2}(a)], and step (ii) cuts these trees along the cell boundaries.
For the color code, the trees of the checks at $v$, $v-\hx$, $v-\hy$ and $v-\hx-\hy$ pass through cell $v$ [Fig.~\ref{fig:step2}(b)], which holds the bits $\alpha_{00}=c_v$ on the legs $r$ and $u_1$, $\alpha_{10}$ on $l$ and $u_2$, $\alpha_{01}$ on $d_1$ and $\alpha_{11}$ on $d_2$, so that
\begin{equation}
T^{ab}_{LRDU}=\delta_{ru_1}\,\delta_{lu_2}\,\delta_{a,\,l+r+d_2}\,\delta_{b,\,r+d_1+d_2},
\label{eq:tensorcolor}
\end{equation}
with $L=l$, $R=r$, $D=(d_1,d_2)$ and $U=(u_1,u_2)$.
A tensor built in this way gives the code state on a torus of any size, since contracting a bond joins the two halves of a cut wire again.
Every bond is crossed by one translate of each edge of the tree in its direction, so a tree with $n_x$ horizontal and $n_y$ vertical edges gives the bond dimensions $D_x=2^{n_x}$ and $D_y=2^{n_y}$; for the color code, $D_x=2$ and $D_y=4$.

\begin{figure}[t]
\centering
\includegraphics{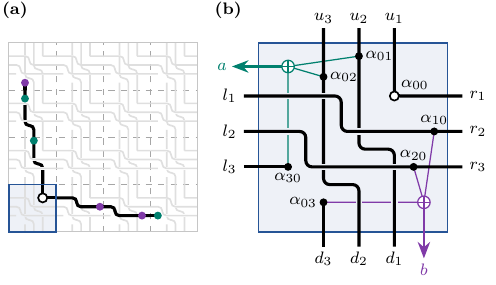}
\caption{The tensor of the gross code, Eq.~\eqref{eq:tensorgross}.
(a) The Steiner trees of all checks, wired as in (b), with the tree of the check at the origin in black.
A vertex of this tree is green if the $a$ qubit of its cell is linked to it and purple if the $b$ qubit is, and the open circle is the Steiner vertex, linked to no qubit.
(b) The tensor of the shaded cell, whose legs form two shift registers.}
\label{fig:tree}
\end{figure}

For the gross code, Eq.~\eqref{eq:gross}, the supports of $f$ and $g$ lie on the two axes, up to three cells away, and the shortest tree joins them through the origin, a Steiner vertex linked to no qubit [Fig.~\ref{fig:tree}(a)].
With three horizontal and three vertical edges, it gives $D_x=D_y=8$.
When the trees are cut along the cell boundaries, the horizontal legs form a shift register: $l_k$ carries the selector $c_{v-k\hx}$ of the $k$th cell to the left, the tensor passes $l_1$ and $l_2$ on to $r_2$ and $r_3$, and $r_1$ carries $c_v$; the vertical legs do the same along $y$ [Fig.~\ref{fig:tree}(b)].
With $L=(l_1,l_2,l_3)$, and likewise for $R$, $D$ and $U$,
\begin{multline}
T^{ab}_{LRDU}=\delta_{r_1u_1}\,\delta_{r_2l_1}\,\delta_{r_3l_2}\,\delta_{u_2d_1}\,\delta_{u_3d_2}\\
\times\delta_{a,\,l_3+d_1+d_2}\,\delta_{b,\,d_3+l_1+l_2}.
\label{eq:tensorgross}
\end{multline}

The bonds of the gross code are the smallest possible.
A strip that winds around $y$ is cut from the rest of the torus by $2L_y$ horizontal bonds, which carry at most $2L_y\log_2D_x$ bits of entanglement.
The entanglement entropy of the strip is the number of $X$ checks that act on both sides of its boundary, minus a correction from products of checks that act trivially on one side~\cite{Fattal2004}.
If each check spans $w_x+1$ columns and $w_y+1$ rows, $2w_xL_y$ checks reach across the boundary, and the correction stays bounded as $L_y$ grows when $f$ and $g$ have no common factor.
Hence $D_x\ge2^{w_x}$ on large tori, and likewise $D_y\ge2^{w_y}$.
The gross code has $w_x=w_y=3$ and saturates both bounds.

\subsection{Virtual symmetries from code symmetries}
\label{sec:symmetries}

In Eq.~\eqref{eq:psi0}, different selector fields can give the same term.
If $\lambda$ marks a set of checks whose product is the identity, then adding $\lambda$ to $c$ applies these checks once more and changes nothing, $\ket{H_X^\dagger(c+\lambda)}=\ket{H_X^\dagger c}$.
Such a relation among the checks, also called a \emph{code symmetry}~\cite{Sahay2026,Li2026sym}, is an assignment of bits $\lambda_v$ to the cells that solves $H_X^\dagger\lambda=0$.

Finding the code symmetries is linear algebra over $\F$.
Cell by cell, $H_X^\dagger\lambda=0$ reads
\begin{equation}
\sum_tf_t\,\lambda_{v-t}=0,\qquad\sum_tg_t\,\lambda_{v-t}=0
\label{eq:codesym}
\end{equation}
for every cell $v$.
The two sums count the checks with $\lambda=1$ that act on the $a$ and on the $b$ qubit of cell $v$: every qubit is flipped an even number of times, which is why these checks multiply to the identity.
On a torus, $\lambda$ lies in $R_L$, and Eq.~\eqref{eq:codesym} is a finite linear system, solved by Gaussian elimination.
Its solutions form $\ker H_X^\dagger$, with $\dim\ker H_X^\dagger=\dim\ker H_Z^\dagger=k/2$~\cite{Bravyi2024}.

A code symmetry acts on the selectors of all cells, and cutting it down to one cell gives an operator on the legs of the tensor.
In the tensor of cell $v$, every virtual qubit carries one of the bits $\alpha_t=c_{v-t}$ (Sec.~\ref{sec:peps}), and the shift $c\to c+\lambda$ flips this bit if $\lambda_{v-t}=1$.
We apply $X$ to every virtual qubit whose bit has $\lambda_{v-t}=1$.
These operators depend on the cell $v$ unless $\lambda$ is the same on all cells.
The flips change the parities $a$ and $b$ by the two sums in Eq.~\eqref{eq:codesym}, which vanish.
The tensor is therefore invariant under the product $X_L\otimes X_R\otimes X_D\otimes X_U$ of these $X$'s on its four legs, a \emph{virtual symmetry}~\cite{Schuch2010}, which gives the pulling-through condition~\cite{Sahinoglu2021,Bultinck2017}
\begin{equation}
H_X^\dagger\lambda=0\quad\Longrightarrow\quad
\tensorpic{\legX{(-0.52,0)}{above}{$X_L$}\legX{(0,-0.52)}{left}{$X_D$}}
=\tensorpic{\legX{(0.52,0)}{above}{$X_R$}\legX{(0,0.52)}{left}{$X_U$}}.
\label{eq:pullthrough}
\end{equation}

\begin{figure}[t]
\centering
\includegraphics{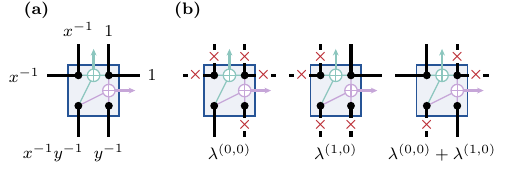}
\caption{The code symmetries of the color code on the tensor of Fig.~\ref{fig:step2}(b), placed at the origin. (a) Each leg carries the monomial of the selector that its bit copies. (b) The three nonzero code symmetries, among which $\lambda^{(0,0)}$ and $\lambda^{(1,0)}$ form a basis; a cross marks $X$.}
\label{fig:colorsym}
\end{figure}

On the infinite plane, Eq.~\eqref{eq:codesym} has infinitely many unknowns, but its solutions follow from algebra.
Read $\lambda$ as the linear function on $R$ that takes the value $\lambda_v$ on the monomial $\tau_v$.
The first sum in Eq.~\eqref{eq:codesym} is then its value on $\tau_v\bar f$, with $\bar f(x,y)=f(x^{-1},y^{-1})$, and the second its value on $\tau_v\bar g$.
A code symmetry is therefore a linear function that vanishes on the ideal $(\bar f,\bar g)$ generated by $\bar f$ and $\bar g$, that is, a linear function on the quotient ring
\begin{equation*}
\mathcal A=R/(\bar f,\bar g).
\end{equation*}
Its dimension $N$ over $\F$ is finite when $f$ and $g$ have no common factor~\cite{Haah2013}, and so is the number of independent code symmetries.\footnote{For the gross code, $N=8$. On the $12\times6$ torus, the periods of the torus leave only six of the eight code symmetries, so that $k=12$ rather than $2N=16$~\cite{Chen2025}.}

This description gives all code symmetries explicitly.
Write $[r]$ for the class of a polynomial $r$ in $\mathcal A$.
The classes of $N$ suitable monomials $\tau_u$ form a basis of $\mathcal A$, and a Gr\"obner basis of the ideal $(\bar f,\bar g)$ provides such monomials~\cite{Wang2026,Chen2025}.
For each of them, the code symmetry $\lambda^u$ takes on cell $w$ the coefficient of $[\tau_u]$ in the expansion of $[\tau_w]$ in this basis.
These $N$ code symmetries form a basis, and a nonzero code symmetry never has finite support, since $R$ has no zero divisors~\cite{AtiyahMacdonald1969}.

For the toric code, with $f=1+x$ and $g=1+y$, Eq.~\eqref{eq:codesym} gives $\lambda_v=\lambda_{v-\hx}=\lambda_{v-\hy}$.
The only nonzero solution has $\lambda_v=1$ on every cell and puts $X$ on all four legs, the well-known $\Z_2$ symmetry of the toric code tensor~\cite{Schuch2010}.
For the color code, $[\tau_w]$ depends only on $w_x+w_y$ modulo three, the color of the hexagon at $w$, and $\mathcal A$ has the basis $[1]$ and $[x]$.
We attach to each virtual leg of the tensor at $v$ the monomial $\tau_{v-t}$ of the selector that its bit $\alpha_t$ copies [Fig.~\ref{fig:colorsym}(a) for $v$ at the origin].
The code symmetries $\lambda^{(0,0)}$ and $\lambda^{(1,0)}$ then apply $X$ to the legs whose monomials have classes containing $[1]$ and $[x]$, respectively [Fig.~\ref{fig:colorsym}(b)].

\subsection{Strings and loops of the virtual symmetries}
\label{sec:strings}

Placed on every tensor, the virtual symmetries of a code symmetry cancel on every bond: the two ends of a bond carry copies of the same selector, so the two tensors that share it put $X$ on both ends or on neither.
Applying a code symmetry to all tensors of a region therefore leaves $X$'s only on the bonds that cross the boundary of the region, where they form a closed loop.
Since every tensor is unchanged, so is the network: a loop that bounds a region acts as the identity.
A loop also measures the charge that it encloses~\cite{Schuch2010}.
A $Z$ error $e$ violates the checks marked by $H_Xe$, with $H_X=(\bar f\ \bar g)$, and gives each of them the sign $(-1)^{c_v}$ in Eq.~\eqref{eq:psi0}, so a loop around a region picks up $-1$ if an odd number of the violated checks inside have $\lambda_v=1$.
Adding the checks violated by an error $e'$ inside the region does not change this sign, since $(H_Xe')\cdot\lambda=e'\cdot H_X^\dagger\lambda=0$, so the sign depends only on the class of the violated checks in $\mathcal A$, their \emph{charge}~\cite{Haah2013}, on which $\lambda$ is a linear function (Sec.~\ref{sec:symmetries})~\cite{Li2026sym}.
On a torus, the region can also be a band of columns.
Its boundary consists of two vertical \emph{cuts}, each through the $L_y$ horizontal bonds between two neighboring columns, and the code symmetry leaves a \emph{string} of $X$'s on each.
The two strings together act as the identity, but a single string $\Gamma_\lambda$ on one cut bounds no region and can change the state,
\begin{equation}
\begin{split}
\toruspic{\fill[stringred!12] (1,1) rectangle (4,4);\draw[stringred,line width=0.9pt,dash pattern=on 2pt off 1.2pt] (1,1) rectangle (4,4);}
&=\toruspic{},\\[3pt]
\toruspic{\draw[stringred,line width=0.9pt,dash pattern=on 2pt off 1.2pt] (5,0)--(5,5);\node[stringred,anchor=west,inner sep=1.5pt,fill=white] at (5.15,2.5) {$\Gamma_\lambda$};}
&=X^{\ell(\lambda)}\,\toruspic{},
\end{split}
\label{eq:loopstring}
\end{equation}
where the grid is the PEPS on the torus, each square is a tensor, and the dashed red lines run through the bonds that carry $X$.
For the qubits to its right, the string flips the copies of the selectors with $\lambda_v=1$ that cross the cut, and a qubit linked to an odd number of them is flipped.
With $\ell(\lambda)$ marking these qubits, the string therefore turns the PEPS into $X^{\ell(\lambda)}\ket{\psi_0}$.

The string of a nonzero code symmetry is a nontrivial logical operator on tori compatible with the anyon-preserving superlattice~\cite{Wang2026}, and can be a stabilizer on other tori (Sec.~\ref{sec:sectors}).
When neither direction is commensurate with the anyon-preserving lattice, some classes need a junction of a vertical and a horizontal string~\cite{Chen2025}.

\subsection{Beyond BB codes}
\label{sec:othercodes}

\begin{figure}[t]
\centering
\includegraphics{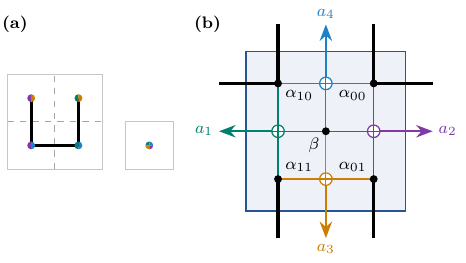}
\caption{The trees and the tensor of the 4.8.8 color code. (a) Left, the tree of the octagon, with each vertex colored by the qubits $a_1$ (green), $a_2$ (purple), $a_3$ (orange) and $a_4$ (blue) linked to it; right, the tree of the square, a single vertex. (b) The tensor, with the bits $\alpha_t$ of the octagon trees and the bit $\beta$ of the square; each qubit is the parity of the bits linked to it.}
\label{fig:color488}
\end{figure}

\begin{figure}[t]
\centering
\includegraphics{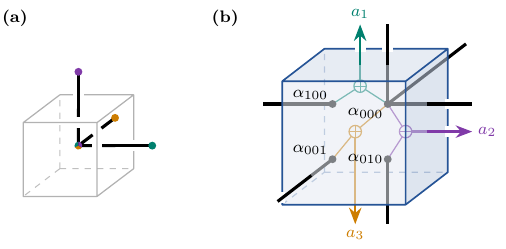}
\caption{The tree and the tensor of the three-dimensional toric code. (a) The tree of the check at the origin in the cube of its cell, hidden edges dashed; each vertex is colored by the qubits linked to it, $a_1$ (green), $a_2$ (purple) and $a_3$ (orange) on the edges along $x$, $y$ and $z$. (b) The tensor in its cell: a leg leaves each face of the cube, and each qubit is the parity of $\alpha_{000}$ and one of the other three bits.}
\label{fig:toric3d}
\end{figure}

The construction is not limited to BB codes.
A translation-invariant topological CSS code may have several qubits and several $X$ checks per cell, in any dimension.
As in Eq.~\eqref{eq:complex}, its matrix $H_X^\dagger$ has one row per qubit and one column per $X$ check of a cell, with entries that are now Laurent polynomials in one variable per direction~\cite{Haah2013,Wang2026}.
In step (i), each $X$ check of the cell gets its own Steiner tree, which connects the supports of the entries in its column, and these trees form a forest.
Step (ii) turns the forest into the tensor as before, and each qubit is the parity of the bits at the supports of the entries in its row of $H_X^\dagger$, as the $a$ qubit of a BB code is the parity of those at the support of $f$.
The network is again $\sum_c\ket{H_X^\dagger c}$, and the bond dimension along direction $i$ is $2^{n_i}$, with $n_i$ the number of edges along $i$ in the forest.

For the 4.8.8 color code on the square-octagon lattice, we take the four qubits $a_1,\dots,a_4$ of a square as a cell, the octagon as its first check and the square as its second,
\begin{equation*}
H_X^\dagger=\begin{pmatrix}x+xy&1\\ 1+y&1\\ y+xy&1\\ 1+x&1\end{pmatrix}.
\end{equation*}
The octagon has the tree of the honeycomb color code, and the square, which acts within its cell, has a single vertex, so the legs are those of Eq.~\eqref{eq:tensorcolor} and the bit $\beta$ of the square lies on no leg (Fig.~\ref{fig:color488}).
In the three-dimensional toric code~\cite{He2026}, the qubits sit on the edges of the cubic lattice and the $X$ checks on its vertices; a cell holds a vertex and the three edges that reach it from the negative directions, so that $H_X^\dagger=(1+x,\,1+y,\,1+z)^{\mathsf T}$.
The tree joins the origin to its three neighbors, and all bonds have dimension $2$ (Fig.~\ref{fig:toric3d}).

Translation invariance is not needed either: for any CSS code with local checks on a lattice, a Steiner tree for every check still gives a PEPS of bounded bond dimension, but its tensor changes from cell to cell.

\section{Decoding with the Steiner PEPS}
\label{sec:decoder}

We now use the Steiner PEPS for exact MLD.
The weight of each logical class is the overlap of the PEPS with a product state set by the noise, which a transfer matrix contracts exactly at a cost exponential only in the short side of the torus (Sec.~\ref{sec:overlap}).
For the gross code on the $12\times6$ torus, the transfer matrices have dimension $2^{18}$, so that each of its $2^{12}$ logical classes can be contracted exactly.
The noise acts only on the physical legs, so the virtual symmetries of the tensor (Sec.~\ref{sec:symmetries}) survive in the transfer matrix for every syndrome.
Their strings (Sec.~\ref{sec:strings}) block-diagonalize the transfer matrix into sectors of fixed anyon flux, and one contraction then gives a whole family of logical classes (Sec.~\ref{sec:sectors}), which reduces the cost.

\subsection{Maximum-likelihood decoding as a contraction}
\label{sec:overlap}

We follow the known reduction of MLD to a tensor-network contraction~\cite{Bravyi2014,Chubb2021b,Chubb2021}.
Under code-capacity bit-flip noise, each qubit suffers an $X$ error independently with probability $p$, and the syndrome is measured without errors.
An error $e$ then has probability $P(e)=\prod_qw_p(e_q)$, with $w_p(0)=1-p$ and $w_p(1)=p$, and gives the syndrome $s=H_Ze$.
We fix a reference error $r_s$ for every syndrome $s$.
The errors with this syndrome then fall into $2^k$ logical classes $r_s+\ell_h+\operatorname{im}H_X^\dagger$, the cosets of the $X$ stabilizer group, and MLD returns the class of largest weight,
\begin{equation}
\begin{gathered}
\hat h=\operatorname*{arg\,max}_hW_h(s),\\
W_h(s)=\sum_{b\in\operatorname{im}H_X^\dagger}P(r_s+\ell_h+b),
\end{gathered}
\label{eq:W}
\end{equation}
where each weight is a sum over exponentially many stabilizers.

\begin{figure}[t]
\centering
\includegraphics{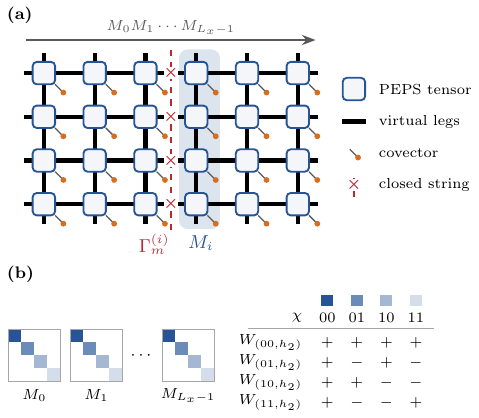}
\caption{Exact MLD. (a) The PEPS capped by $r_s+\ell_h$ gives $2^{k/2}W_h(s)$; each column is a transfer matrix $M_i$, and a string $\Gamma^{(i)}_m$ adds $\ell(\lambda_m)$ to the cap. (b) For $k=4$, each $M_i$ is block diagonal in the flux sector $\chi$, and Eq.~\eqref{eq:classes} gives the four classes with the same $h_2$ from one chain.}
\label{fig:decoder}
\end{figure}

This sum is an overlap of a tensor network with a product state.
The state
\begin{equation}
\ket{\varphi_r}=\bigotimes_q\bigl[w_p(r_q)\ket0+w_p(r_q+1)\ket1\bigr]
\end{equation}
has $\braket{\varphi_r}{e}=P(r+e)$ for every configuration $e$, and, without normalization, $\ket{\psi_h}=\sum_c\ket{\ell_h+H_X^\dagger c}$, so
\begin{equation}
\braket{\varphi_{r_s}}{\psi_h}=\sum_cP(r_s+\ell_h+H_X^\dagger c)=2^{k/2}\,W_h(s).
\label{eq:overlap}
\end{equation}
The factor $2^{k/2}$ counts the selector fields with the same $H_X^\dagger c$, which differ by the code symmetries of Sec.~\ref{sec:symmetries}.
The overlap $\mathcal{Z}(r)=\braket{\varphi_r}{\psi_0}$, with $W_h(s)=2^{-k/2}\mathcal{Z}(r_s+\ell_h)$, is the PEPS with the physical leg of every qubit $q$ capped by the covector $(1-p,p)$ or $(p,1-p)$ for $r_q=0$ or $1$ [Fig.~\ref{fig:decoder}(a)].
In statistical-mechanics terms, $\mathcal{Z}$ is the partition function of a random spin model on its Nishimori line, with the selectors as spins, one coupling for every qubit among the checks that act on it, and the logical classes as boundary conditions~\cite{Nishimori1981,Dennis2002}.

The tensors of column $i$, capped by $r=r_s+\ell_h$, form a transfer matrix $M_i(r)$ between the cuts on its two sides, of dimension $D_x^{L_y}$.
On the torus, the transfer matrices of all columns form a closed \emph{chain}, and the capped network is its trace,
\begin{equation}
\mathcal{Z}(r)=\Tr\bigl(M_0(r)M_1(r)\cdots M_{L_x-1}(r)\bigr).
\label{eq:trace}
\end{equation}
Because the $M_i(r)$ depend on $r$, they differ from column to column, and the chain has to be multiplied out in full.

\begin{figure*}[t]
\centering
\includegraphics{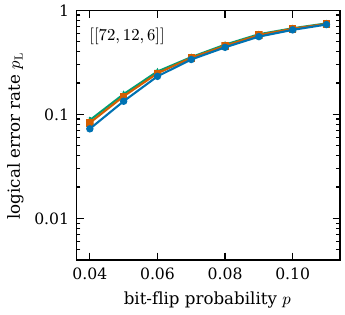}\hfill
\includegraphics{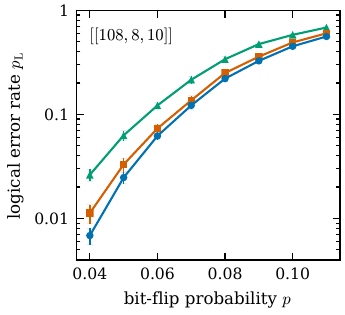}\hfill
\includegraphics{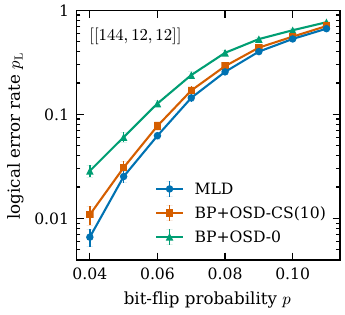}
\caption{Logical error rate of the $[[72,12,6]]$, $[[108,8,10]]$ and $[[144,12,12]]$ codes for exact MLD and for BP+OSD, with OSD of order $0$ (BP+OSD-0) and with a combination sweep of order $10$ (BP+OSD-CS(10)). For each code, all decoders see the same errors: $8000$ at $p=0.04$, $5000$ at $p=0.05$ and $0.06$, and $2000$ from $p=0.07$ on. BP is min-sum with scaling factor $0.625$, at most $1000$ iterations and the true $p$ as prior.}
\label{fig:gross}
\end{figure*}

\begin{figure}[t]
\centering
\includegraphics[width=\columnwidth]{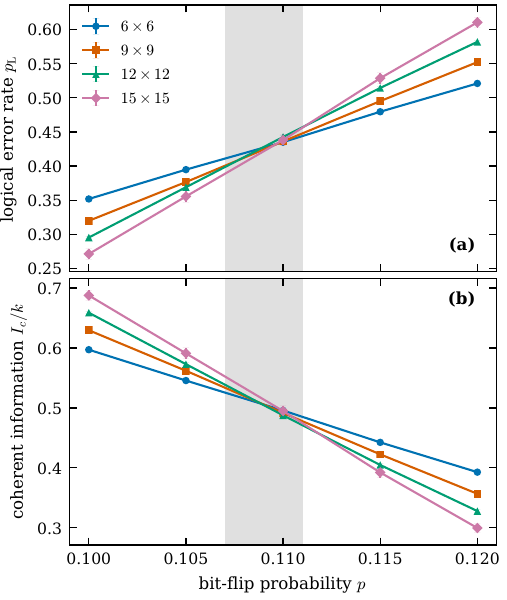}
\caption{The color code on $L\times L$ tori. (a) Logical error rate of MLD. (b) Coherent information per logical qubit. The gray band marks $p_c=0.109(2)$~\cite{Katzgraber2009}. Each point averages over $7\times10^4$ errors for $L=6$, $9$ and $12$ and over $4000$ for $L=15$.}
\label{fig:colour}
\end{figure}

\subsection{Block diagonalization of the transfer matrix}
\label{sec:sectors}

One trace gives one class weight, and the strings of Sec.~\ref{sec:strings} reduce the work for all $2^k$ classes.
We label the code symmetries on the torus by their coordinates $m\in\F^{k/2}$ in a basis and write $\Gamma^{(i)}_m$ for the string of $\lambda_m$ on the cut to the left of column $i$.
Capping the physical legs leaves the virtual legs untouched, so a string can still be pulled through a column for every $r$,
\begin{equation}
\Gamma^{(i)}_mM_i(r)=M_i(r)\Gamma^{(i+1)}_m.
\label{eq:stringpull}
\end{equation}
The strings on one cut commute and square to one, and Eq.~\eqref{eq:stringpull} makes them a commuting set of symmetries of the transfer matrices; their joint eigenspaces, labeled by $\chi\in\F^{k/2}$ with eigenvalues $(-1)^{\chi\cdot m}$, split every cut.
Every $M_i(r)$ is therefore block diagonal in $\chi$ [Fig.~\ref{fig:decoder}(b)], and we write $M_\chi(r)$ for the product of the blocks of sector $\chi$ around the chain, so that
\begin{equation*}
\mathcal{Z}(r)=\sum_\chi\Tr M_\chi(r).
\end{equation*}
Since a loop measures the charge that it encloses (Sec.~\ref{sec:strings}), $\chi$ is the anyon flux through the cylinder.

Inserted on one cut, a string multiplies the sector $\chi$ by $(-1)^{\chi\cdot m}$ and, as a logical operator, adds $\ell(\lambda_m)$ to the error.
On tori where the strings of different code symmetries change the logical class differently, as for the $[[72,12,6]]$ and $[[144,12,12]]$ codes, we choose the logical basis so that $\ell(\lambda_m)$ shifts the first half of $h=(h_1,h_2)$ by $m$, and the sector traces of the chain capped with $r_s+\ell_{(0,h_2)}$ give
\begin{equation}
W_{(h_1,h_2)}(s)=2^{-k/2}\sum_\chi(-1)^{\chi\cdot h_1}\,\Tr M_\chi\bigl(r_s+\ell_{(0,h_2)}\bigr).
\label{eq:classes}
\end{equation}
For the gross code, $2^6$ chains of $2^6$ blocks of dimension $2^{12}$ thus replace $2^{12}$ chains of dimension $2^{18}$.
The trace of a chain costs of order the square of its dimension, so each chain is $2^6$ times cheaper and $2^6$ times fewer chains are needed, which reduces the cost by a factor of $2^{12}$; on other tori, such as $9\times6$, one chain gives fewer classes.\footnote{In general, let $\gamma(m)\in\F^k$ be the logical class of $\ell(\lambda_m)$ and $k_1\le k/2$ the rank of $\gamma$. The chain capped with $r_s+\ell_{h_2}$ then gives the weights of the $2^{k_1}$ classes $h_2+\gamma(m)$, $W_{h_2+\gamma(m)}(s)=2^{-k/2}\sum_\chi(-1)^{\chi\cdot m}\Tr M_\chi(r_s+\ell_{h_2})$, whose sum is $2^{k_1-k/2}\Tr M_{\chi=0}(r_s+\ell_{h_2})$, and $2^{k-k_1}$ chains give all classes. On the $9\times6$ torus, only two of the four independent strings change the logical class, so $k_1=2$, and $2^6$ chains of $2^2$ classes each give all $2^8$ classes of the $[[108,8,10]]$ code.}
Most chains need not be computed in full: the marginal of a chain, $\bar W_{h_2}=\sum_{h_1}W_{(h_1,h_2)}=\Tr M_{\chi=0}(r_s+\ell_{(0,h_2)})$, bounds all its class weights, so Algorithm~\ref{alg:mld} computes the full chains in decreasing order of $\bar W_{h_2}$ and stops early.
For the gross code, it computes $1.01$ full chains per syndrome on average at $p=0.04$ and $3.02$ at $p=0.11$.

\begin{algorithm}[H]
\caption{Exact MLD for one syndrome $s$.}
\label{alg:mld}
\begin{algorithmic}[1]
\State choose a reference error $r_s$ with syndrome $s$
\For{each $h_2$}
  \State $\bar W_{h_2}\gets\Tr M_{\chi=0}(r_s+\ell_{(0,h_2)})$
\EndFor
\State $W^*\gets0$
\For{$h_2$ in decreasing order of $\bar W_{h_2}$}
  \If{$W^*\ge\bar W_{h_2}$} \textbf{break} \EndIf
  \State compute $\Tr M_\chi(r_s+\ell_{(0,h_2)})$ for all $\chi$
  \State $W_{(h_1,h_2)}(s)\gets$ Eq.~\eqref{eq:classes} for all $h_1$
  \State $W^*\gets\max\bigl(W^*,\max_{h_1}W_{(h_1,h_2)}(s)\bigr)$
\EndFor
\State $\hat h\gets$ the class of $W^*$, and $\max_hq(h|s)\gets W^*/\sum_{h_2}\bar W_{h_2}$
\end{algorithmic}
\end{algorithm}

\subsection{Logical error rate}
\label{sec:results}

Exact MLD gives the lowest logical error rate of a code,
\begin{equation}
\ler=1-\E_s\max_hq(h|s),\qquad q(h|s)=\frac{W_h(s)}{\sum_{h'}W_{h'}(s)},
\label{eq:pfail}
\end{equation}
where $q$ is the posterior of the logical class.
We sample errors $e$ and estimate $\ler$ by the average of $1-\max_hq(h|s)$ over their syndromes $s=H_Ze$.
We compute it for the gross code and for the $[[72,12,6]]$ and $[[108,8,10]]$ codes with the same polynomials.
As a check of the method, we also compute it for the color code on $L\times L$ tori with $L=6$, $9$, $12$ and $15$, whose threshold is known.

Figure~\ref{fig:gross} compares MLD with BP+OSD~\cite{Panteleev2021,Roffe2020} on the gross code and on the $[[72,12,6]]$ and $[[108,8,10]]$ codes.
On the gross code, BP+OSD with a combination sweep of order $10$ fails only $1.06(1)$ times as often as MLD at $p=0.11$, but $1.64(15)$ times as often at $p=0.04$.
On all three codes, this ratio grows as the error rate decreases.

Figure~\ref{fig:colour} shows $\ler$ for the color code, together with the coherent information $\Ic=k-H(h|s)$, where $H(h|s)=\E_s[-\sum_hq\log_2q]$ is the entropy of the posterior.
The curves of successive sizes cross near the threshold~\cite{Colmenarez2024,Fan2024}: the crossings lie between $p=0.1077(4)$ and $0.1118(10)$, in agreement with the known value $p_c=0.109(2)$ of the random three-body Ising model~\cite{Katzgraber2009}.

\subsection{Coherent errors}
\label{sec:beyond}

\begin{figure}[t]
\centering
\includegraphics[width=\columnwidth]{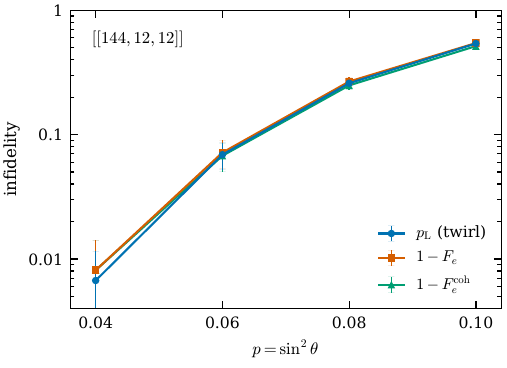}
\caption{Coherent $X$ rotations on the gross code, with $p=\sin^2\theta$: the logical error rate $\ler$ of the Pauli twirl with MLD, and the infidelities of the rotation with the same correction, $1-F_e$, and with the best Pauli correction, $1-F_e^{\mathrm{coh}}$. All three are estimated from the first $500$ errors of Fig.~\ref{fig:gross} at $p=0.04$ and $0.06$ and from the first $1000$ at $p=0.08$ and $0.10$.}
\label{fig:coherent}
\end{figure}

The contraction of Sec.~\ref{sec:overlap} also applies to coherent errors~\cite{Darmawan2017}.
We apply the rotation $e^{-i\theta X}=\cos\theta-i\sin\theta\,X$ to every qubit and then measure the syndrome without errors.
For the outcome $s$, a code state $\ket{\psi}$ becomes $X^{r_s}\sum_hW^{\mathrm{coh}}_h(s)X^{\ell_h}\ket{\psi}$ up to normalization, with the class amplitudes
\begin{equation}
W^{\mathrm{coh}}_h(s)=\sum_{b\in\operatorname{im}H_X^\dagger}\cos^{n-|e|}\theta\,(-i\sin\theta)^{|e|},
\label{eq:amplitude}
\end{equation}
where $e=r_s+\ell_h+b$ and $|e|$ is its weight.
This is the weight of Eq.~\eqref{eq:W} with amplitudes in place of probabilities, so the same contraction gives it, with the covector $(\cos\theta,-i\sin\theta)$ in place of $(1-p,p)$.
The strings still pull through the capped columns, and Eq.~\eqref{eq:classes} holds for the amplitudes: for the gross code, $2^6$ chains give all $2^{12}$ of them.

A coherent error is commonly approximated by its Pauli twirl~\cite{Darmawan2017,Bravyi2018}, here the bit-flip noise of Sec.~\ref{sec:overlap} with $p=\sin^2\theta$.
The class weight $W_h(s)$ of the twirl sums the probabilities of the errors in a class, whereas $W^{\mathrm{coh}}_h(s)$ sums their complex amplitudes, which interfere.
We compare three scenarios by the entanglement fidelity of the $k$ logical qubits~\cite{Schumacher1996}:
\begin{enumerate}\renewcommand{\labelenumi}{(\roman{enumi})}\setlength{\itemsep}{2pt}\setlength{\parsep}{0pt}
\item The bit-flip error model (twirl), corrected by $X^{r_s+\ell_{\hat h}}$ with the class $\hat h$ of MLD.
Its fidelity is the probability of success, $1-\ler=\sum_sW_{\hat h}(s)$.
\item The coherent-error model (rotation), with the same correction, as applied by a decoder that assumes the twirl.
Its fidelity is
\begin{equation}
F_e=\sum_s\bigl|W^{\mathrm{coh}}_{\hat h}(s)\bigr|^2.
\label{eq:fidelity}
\end{equation}
\item The coherent-error model (rotation), with the best Pauli correction, which replaces $\hat h$ by $\hat h^{\mathrm{coh}}=\operatorname*{arg\,max}_h|W^{\mathrm{coh}}_h(s)|$.
Its fidelity is $F_e^{\mathrm{coh}}=\sum_s|W^{\mathrm{coh}}_{\hat h^{\mathrm{coh}}}(s)|^2$.
\end{enumerate}
Scenarios (i) and (ii) differ only in the noise, so they test whether the twirl predicts the fidelity of MLD under the rotation; (ii) and (iii) differ only in the correction and show what knowing the amplitudes gains.\footnote{We draw the errors from the twirl and estimate $F_e$ as the average of $|W^{\mathrm{coh}}_{\hat h}(s)|^2/\sum_hW_h(s)$, and $F_e^{\mathrm{coh}}$ likewise, with the ratio $\sum_h|W^{\mathrm{coh}}_h(s)|^2/\sum_hW_h(s)$, whose mean is one, as a control variate; this needs all $2^6$ chains for every syndrome.}

Figure~\ref{fig:coherent} compares the three scenarios on the gross code.
For the surface code, the twirl is known to misjudge coherent errors~\cite{Bravyi2018,Venn2023}.
On the gross code, in contrast, it predicts the fidelity of MLD under the rotation for $p$ between $0.04$ and $0.10$, so the MLD curve of Fig.~\ref{fig:gross} also holds for the rotation in this range.
A possible explanation lies in the interference between the errors of a class, which may make the two fidelities differ.
Errors of equal weight interfere constructively, and errors whose weights differ by two interfere destructively.
On the surface code, a class contains many strings of equal length, whereas few errors of equal weight lie in the same class of the gross code.
Knowing the amplitudes helps a Pauli correction little: at $p=0.10$, $\hat h^{\mathrm{coh}}$ differs from $\hat h$ on $28(1)\%$ of the syndromes, but $F_e^{\mathrm{coh}}-F_e=0.030(2)$ at $F_e=0.46$.

\subsection{Approximate contraction}
\begin{figure}[t]
  \centering
  \includegraphics[width=\columnwidth]{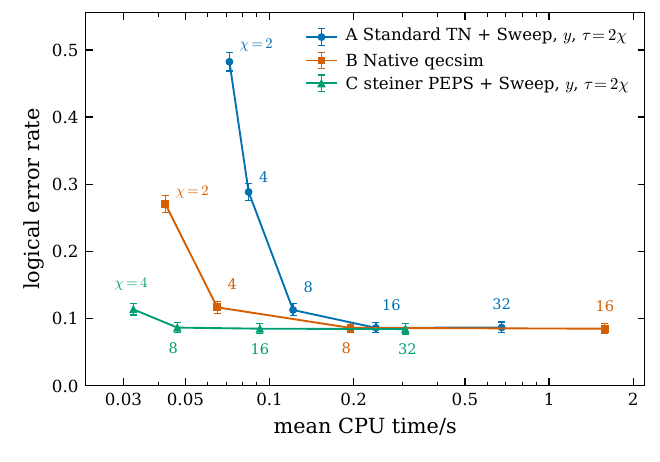}
  \caption{Approximate decoding of the distance-$31$ triangular $6.6.6$ color code with open boundaries under bit-flip noise with $p=0.10$ and perfect syndrome measurements. The logical error rate is plotted against the mean CPU time for (A) the tensor network on the Tanner graph, contracted with \texttt{SweepContractor}, (B) the native color-code MPS decoder of \texttt{qecsim} and (C) the Steiner PEPS contracted with \texttt{SweepContractor}.
  Labels give the retained MPS bond dimension $\chi_{\mathrm{MPS}}$, written $\chi$ in the plot.}
  \label{fig:approximate_contraction}
\end{figure}

When the exact contraction is too costly, the Steiner PEPS can be contracted approximately.
We contract the capped PEPS with a boundary matrix product state (MPS), compressing its bonds to a retained dimension $\chi_{\mathrm{MPS}}$ as the contraction proceeds~\cite{Bravyi2014,Chubb2021}.
This gives approximate class weights $\widetilde W_h(s)$, and the decoder selects the class with the largest one.
We test this on a distance-$31$ triangular $6.6.6$ color code with open boundaries at bit-flip probability $p=0.10$.
On this patch, the edge and corner tensors follow from the bulk tensor by fixing the selectors of absent checks to zero and omitting the physical qubits outside the patch.

Figure~\ref{fig:approximate_contraction} compares the Steiner PEPS with the tensor network on the Tanner graph of the code, both contracted with \texttt{SweepContractor}~\cite{Chubb2021}, and with the native color-code MPS decoder of \texttt{qecsim}~\cite{Tuckett2019Tailoring,qecsim}.
Both \texttt{SweepContractor} calculations sweep along $y$, with the truncation threshold of the package set to $\tau=2\chi_{\mathrm{MPS}}$.
The Steiner PEPS reaches a logical error rate of approximately $0.087$ at $\chi_{\mathrm{MPS}}=8$, with a mean CPU time of about $0.05\,\mathrm{s}$, compared with about $0.24\,\mathrm{s}$ for the Tanner-graph network at $\chi_{\mathrm{MPS}}=16$ and $0.20\,\mathrm{s}$ for \texttt{qecsim} at $\chi_{\mathrm{MPS}}=8$.
At comparable logical error rates, the Steiner PEPS is thus four to five times faster in this benchmark.
Since the two \texttt{SweepContractor} calculations differ only in the network, the gain comes from the Steiner PEPS and not from the contraction algorithm.

\section{Discussion and outlook}
\label{sec:outlook}

We have constructed the Steiner PEPS for BB codes, and the construction applies to other topological CSS codes in any dimension.
We used it for exact maximum-likelihood decoding of the $[[144,12,12]]$ gross code under bit-flip noise.
Two features of the construction make this decoding feasible with the transfer-matrix method.
\begin{enumerate}\renewcommand{\labelenumi}{(\roman{enumi})}\setlength{\itemsep}{2pt}\setlength{\parsep}{0pt}
\item The Steiner trees keep the bonds small: for the gross code, the bond dimension is $8$, which an entanglement argument shows to be optimal on large tori.
\item The virtual symmetries of the PEPS split the transfer matrix into sectors of fixed anyon flux, which further reduces the cost of maximum-likelihood decoding, by a factor of $2^{12}$ for the gross code.
\end{enumerate}
The resulting optimal logical error rates show that belief propagation with ordered-statistics decoding falls further behind as the error rate decreases.
The same contraction gives the amplitudes of the logical classes under coherent errors, for which the Pauli twirl predicts the fidelity of maximum-likelihood decoding on the gross code at error rates between $0.04$ and $0.10$.
Contracted approximately, the Steiner PEPS also decodes a distance-$31$ color code four to five times faster than the tensor network on the Tanner graph of the code, at comparable accuracy.

The entanglement argument gives only a lower bound on the bond dimension.
The Steiner PEPS of the gross code reaches it, so its bonds are optimal there.
However, for codes where the Steiner PEPS stays above the bound, we do not know whether a smaller PEPS exists.
In the color code, for example, the bound is $2$ in both directions, but the Steiner PEPS has bond dimension $4$ along $y$.
Translations of the color code permute its anyon types, and this may force larger bonds than the entanglement bound suggests.

Exact decoding is limited by the dimension of the transfer matrix, which grows exponentially with the length of the short side of the torus.
Depolarizing noise correlates the $X$ and $Z$ errors on each qubit, so the network becomes two Steiner PEPS, one for each kind of check, coupled on every qubit by the noise, and the dimension of the transfer matrix is therefore squared.
Measurement errors add a time direction and make the network three-dimensional.
In both cases the contraction has to be approximate, as for the color code above, and the flux sectors may reduce its cost as they do for exact decoding.

\begin{acknowledgments}
This work was supported by the National Natural Science Foundation of China under Grant No.~12575022, the Scientific Research Innovation Capability Support Project for Young Faculty under Grant No.~ZY2025157, the Shanghai Committee of Science and Technology under Grant No.~25LZ2600800, and the Tsinghua Dushi Program.
\end{acknowledgments}

\section*{Data and code availability}
The Python package \texttt{bbpeps}, which constructs the Steiner PEPS and its virtual symmetries and carries out the exact decoding of Sec.~\ref{sec:decoder}, is available at \url{https://github.com/fault-intolerant/bbpeps}~\cite{RepoNotes}.
The same repository contains the data of Figs.~\ref{fig:gross} to~\ref{fig:coherent} and the scripts that sampled and plotted them.

\bibliography{reference}

\begin{thebibliography}{46}%
\makeatletter
\providecommand \@ifxundefined [1]{%
 \@ifx{#1\undefined}
}%
\providecommand \@ifnum [1]{%
 \ifnum #1\expandafter \@firstoftwo
 \else \expandafter \@secondoftwo
 \fi
}%
\providecommand \@ifx [1]{%
 \ifx #1\expandafter \@firstoftwo
 \else \expandafter \@secondoftwo
 \fi
}%
\providecommand \natexlab [1]{#1}%
\providecommand \enquote  [1]{``#1''}%
\providecommand \bibnamefont  [1]{#1}%
\providecommand \bibfnamefont [1]{#1}%
\providecommand \citenamefont [1]{#1}%
\providecommand \href@noop [0]{\@secondoftwo}%
\providecommand \href [0]{\begingroup \@sanitize@url \@href}%
\providecommand \@href[1]{\@@startlink{#1}\@@href}%
\providecommand \@@href[1]{\endgroup#1\@@endlink}%
\providecommand \@sanitize@url [0]{\catcode `\\12\catcode `\$12\catcode
  `\&12\catcode `\#12\catcode `\^12\catcode `\_12\catcode `\%12\relax}%
\providecommand \@@startlink[1]{}%
\providecommand \@@endlink[0]{}%
\providecommand \url  [0]{\begingroup\@sanitize@url \@url }%
\providecommand \@url [1]{\endgroup\@href {#1}{\urlprefix }}%
\providecommand \urlprefix  [0]{URL }%
\providecommand \Eprint [0]{\href }%
\providecommand \doibase [0]{https://doi.org/}%
\providecommand \selectlanguage [0]{\@gobble}%
\providecommand \bibinfo  [0]{\@secondoftwo}%
\providecommand \bibfield  [0]{\@secondoftwo}%
\providecommand \translation [1]{[#1]}%
\providecommand \BibitemOpen [0]{}%
\providecommand \bibitemStop [0]{}%
\providecommand \bibitemNoStop [0]{.\EOS\space}%
\providecommand \EOS [0]{\spacefactor3000\relax}%
\providecommand \BibitemShut  [1]{\csname bibitem#1\endcsname}%
\let\auto@bib@innerbib\@empty
\bibitem [{\citenamefont {Verstraete}\ \emph {et~al.}(2006)\citenamefont
  {Verstraete}, \citenamefont {Wolf}, \citenamefont {Perez-Garcia},\ and\
  \citenamefont {Cirac}}]{Verstraete2006}%
  \BibitemOpen
  \bibfield  {author} {\bibinfo {author} {\bibfnamefont {F.}~\bibnamefont
  {Verstraete}}, \bibinfo {author} {\bibfnamefont {M.~M.}\ \bibnamefont
  {Wolf}}, \bibinfo {author} {\bibfnamefont {D.}~\bibnamefont {Perez-Garcia}},\
  and\ \bibinfo {author} {\bibfnamefont {J.~I.}\ \bibnamefont {Cirac}},\
  }\bibfield  {title} {\bibinfo {title} {Criticality, the area law, and the
  computational power of projected entangled pair states},\ }\href
  {https://doi.org/10.1103/PhysRevLett.96.220601} {\bibfield  {journal}
  {\bibinfo  {journal} {Phys. Rev. Lett.}\ }\textbf {\bibinfo {volume} {96}},\
  \bibinfo {pages} {220601} (\bibinfo {year} {2006})},\ \Eprint
  {https://arxiv.org/abs/quant-ph/0601075} {arXiv:quant-ph/0601075}
  \BibitemShut {NoStop}%
\bibitem [{\citenamefont {Cao}\ and\ \citenamefont {Lackey}(2022)}]{Cao2022}%
  \BibitemOpen
  \bibfield  {author} {\bibinfo {author} {\bibfnamefont {C.}~\bibnamefont
  {Cao}}\ and\ \bibinfo {author} {\bibfnamefont {B.}~\bibnamefont {Lackey}},\
  }\bibfield  {title} {\bibinfo {title} {Quantum lego: Building quantum error
  correction codes from tensor networks},\ }\href
  {https://doi.org/10.1103/PRXQuantum.3.020332} {\bibfield  {journal} {\bibinfo
   {journal} {PRX Quantum}\ }\textbf {\bibinfo {volume} {3}},\ \bibinfo {pages}
  {020332} (\bibinfo {year} {2022})},\ \Eprint
  {https://arxiv.org/abs/2109.08158} {arXiv:2109.08158} \BibitemShut {NoStop}%
\bibitem [{\citenamefont {Farrelly}\ \emph {et~al.}(2021)\citenamefont
  {Farrelly}, \citenamefont {Harris}, \citenamefont {McMahon},\ and\
  \citenamefont {Stace}}]{Farrelly2021}%
  \BibitemOpen
  \bibfield  {author} {\bibinfo {author} {\bibfnamefont {T.}~\bibnamefont
  {Farrelly}}, \bibinfo {author} {\bibfnamefont {R.~J.}\ \bibnamefont
  {Harris}}, \bibinfo {author} {\bibfnamefont {N.~A.}\ \bibnamefont
  {McMahon}},\ and\ \bibinfo {author} {\bibfnamefont {T.~M.}\ \bibnamefont
  {Stace}},\ }\bibfield  {title} {\bibinfo {title} {Tensor-network codes},\
  }\href {https://doi.org/10.1103/PhysRevLett.127.040507} {\bibfield  {journal}
  {\bibinfo  {journal} {Phys. Rev. Lett.}\ }\textbf {\bibinfo {volume} {127}},\
  \bibinfo {pages} {040507} (\bibinfo {year} {2021})},\ \Eprint
  {https://arxiv.org/abs/2009.10329} {arXiv:2009.10329} \BibitemShut {NoStop}%
\bibitem [{\citenamefont {Ferris}\ and\ \citenamefont
  {Poulin}(2014)}]{Ferris2014}%
  \BibitemOpen
  \bibfield  {author} {\bibinfo {author} {\bibfnamefont {A.~J.}\ \bibnamefont
  {Ferris}}\ and\ \bibinfo {author} {\bibfnamefont {D.}~\bibnamefont
  {Poulin}},\ }\bibfield  {title} {\bibinfo {title} {Tensor networks and
  quantum error correction},\ }\href
  {https://doi.org/10.1103/PhysRevLett.113.030501} {\bibfield  {journal}
  {\bibinfo  {journal} {Phys. Rev. Lett.}\ }\textbf {\bibinfo {volume} {113}},\
  \bibinfo {pages} {030501} (\bibinfo {year} {2014})},\ \Eprint
  {https://arxiv.org/abs/1312.4578} {arXiv:1312.4578} \BibitemShut {NoStop}%
\bibitem [{\citenamefont {Bravyi}\ \emph {et~al.}(2014)\citenamefont {Bravyi},
  \citenamefont {Suchara},\ and\ \citenamefont {Vargo}}]{Bravyi2014}%
  \BibitemOpen
  \bibfield  {author} {\bibinfo {author} {\bibfnamefont {S.}~\bibnamefont
  {Bravyi}}, \bibinfo {author} {\bibfnamefont {M.}~\bibnamefont {Suchara}},\
  and\ \bibinfo {author} {\bibfnamefont {A.}~\bibnamefont {Vargo}},\ }\bibfield
   {title} {\bibinfo {title} {Efficient algorithms for maximum likelihood
  decoding in the surface code},\ }\href
  {https://doi.org/10.1103/PhysRevA.90.032326} {\bibfield  {journal} {\bibinfo
  {journal} {Phys. Rev. A}\ }\textbf {\bibinfo {volume} {90}},\ \bibinfo
  {pages} {032326} (\bibinfo {year} {2014})},\ \Eprint
  {https://arxiv.org/abs/1405.4883} {arXiv:1405.4883} \BibitemShut {NoStop}%
\bibitem [{\citenamefont {Kissinger}(2022)}]{Kissinger2022}%
  \BibitemOpen
  \bibfield  {author} {\bibinfo {author} {\bibfnamefont {A.}~\bibnamefont
  {Kissinger}},\ }\href@noop {} {\bibinfo {title} {Phase-free {ZX} diagrams are
  {CSS} codes (...or how to graphically grok the surface code)}} (\bibinfo
  {year} {2022}),\ \Eprint {https://arxiv.org/abs/2204.14038}
  {arXiv:2204.14038} \BibitemShut {NoStop}%
\bibitem [{\citenamefont {Calderbank}\ and\ \citenamefont
  {Shor}(1996)}]{CalderbankShor1996}%
  \BibitemOpen
  \bibfield  {author} {\bibinfo {author} {\bibfnamefont {A.~R.}\ \bibnamefont
  {Calderbank}}\ and\ \bibinfo {author} {\bibfnamefont {P.~W.}\ \bibnamefont
  {Shor}},\ }\bibfield  {title} {\bibinfo {title} {Good quantum
  error-correcting codes exist},\ }\href
  {https://doi.org/10.1103/PhysRevA.54.1098} {\bibfield  {journal} {\bibinfo
  {journal} {Phys. Rev. A}\ }\textbf {\bibinfo {volume} {54}},\ \bibinfo
  {pages} {1098} (\bibinfo {year} {1996})},\ \Eprint
  {https://arxiv.org/abs/quant-ph/9512032} {arXiv:quant-ph/9512032}
  \BibitemShut {NoStop}%
\bibitem [{\citenamefont {Steane}(1996)}]{Steane1996}%
  \BibitemOpen
  \bibfield  {author} {\bibinfo {author} {\bibfnamefont {A.~M.}\ \bibnamefont
  {Steane}},\ }\bibfield  {title} {\bibinfo {title} {Multiple-particle
  interference and quantum error correction},\ }\href
  {https://doi.org/10.1098/rspa.1996.0136} {\bibfield  {journal} {\bibinfo
  {journal} {Proc. R. Soc. Lond. A}\ }\textbf {\bibinfo {volume} {452}},\
  \bibinfo {pages} {2551} (\bibinfo {year} {1996})},\ \Eprint
  {https://arxiv.org/abs/quant-ph/9601029} {arXiv:quant-ph/9601029}
  \BibitemShut {NoStop}%
\bibitem [{\citenamefont {Verstraete}\ and\ \citenamefont
  {Cirac}(2004)}]{Verstraete2004}%
  \BibitemOpen
  \bibfield  {author} {\bibinfo {author} {\bibfnamefont {F.}~\bibnamefont
  {Verstraete}}\ and\ \bibinfo {author} {\bibfnamefont {J.~I.}\ \bibnamefont
  {Cirac}},\ }\href@noop {} {\bibinfo {title} {Renormalization algorithms for
  quantum-many body systems in two and higher dimensions}} (\bibinfo {year}
  {2004}),\ \Eprint {https://arxiv.org/abs/cond-mat/0407066}
  {arXiv:cond-mat/0407066} \BibitemShut {NoStop}%
\bibitem [{\citenamefont {Schuch}\ \emph {et~al.}(2010)\citenamefont {Schuch},
  \citenamefont {Cirac},\ and\ \citenamefont
  {P{\'e}rez-Garc{\'\i}a}}]{Schuch2010}%
  \BibitemOpen
  \bibfield  {author} {\bibinfo {author} {\bibfnamefont {N.}~\bibnamefont
  {Schuch}}, \bibinfo {author} {\bibfnamefont {I.}~\bibnamefont {Cirac}},\ and\
  \bibinfo {author} {\bibfnamefont {D.}~\bibnamefont {P{\'e}rez-Garc{\'\i}a}},\
  }\bibfield  {title} {\bibinfo {title} {{PEPS} as ground states: Degeneracy
  and topology},\ }\href {https://doi.org/10.1016/j.aop.2010.05.008} {\bibfield
   {journal} {\bibinfo  {journal} {Ann. Phys.}\ }\textbf {\bibinfo {volume}
  {325}},\ \bibinfo {pages} {2153} (\bibinfo {year} {2010})},\ \Eprint
  {https://arxiv.org/abs/1001.3807} {arXiv:1001.3807} \BibitemShut {NoStop}%
\bibitem [{\citenamefont {{\c{S}}ahino{\u{g}}lu}\ \emph
  {et~al.}(2021)\citenamefont {{\c{S}}ahino{\u{g}}lu}, \citenamefont
  {Williamson}, \citenamefont {Bultinck}, \citenamefont {Mari{\"e}n},
  \citenamefont {Haegeman}, \citenamefont {Schuch},\ and\ \citenamefont
  {Verstraete}}]{Sahinoglu2021}%
  \BibitemOpen
  \bibfield  {author} {\bibinfo {author} {\bibfnamefont {M.~B.}\ \bibnamefont
  {{\c{S}}ahino{\u{g}}lu}}, \bibinfo {author} {\bibfnamefont {D.}~\bibnamefont
  {Williamson}}, \bibinfo {author} {\bibfnamefont {N.}~\bibnamefont
  {Bultinck}}, \bibinfo {author} {\bibfnamefont {M.}~\bibnamefont
  {Mari{\"e}n}}, \bibinfo {author} {\bibfnamefont {J.}~\bibnamefont
  {Haegeman}}, \bibinfo {author} {\bibfnamefont {N.}~\bibnamefont {Schuch}},\
  and\ \bibinfo {author} {\bibfnamefont {F.}~\bibnamefont {Verstraete}},\
  }\bibfield  {title} {\bibinfo {title} {Characterizing topological order with
  matrix product operators},\ }\href
  {https://doi.org/10.1007/s00023-020-00992-4} {\bibfield  {journal} {\bibinfo
  {journal} {Ann. Henri Poincar{\'e}}\ }\textbf {\bibinfo {volume} {22}},\
  \bibinfo {pages} {563} (\bibinfo {year} {2021})},\ \Eprint
  {https://arxiv.org/abs/1409.2150} {arXiv:1409.2150} \BibitemShut {NoStop}%
\bibitem [{\citenamefont {Bultinck}\ \emph {et~al.}(2017)\citenamefont
  {Bultinck}, \citenamefont {Mari{\"e}n}, \citenamefont {Williamson},
  \citenamefont {{\c{S}}ahino{\u{g}}lu}, \citenamefont {Haegeman},\ and\
  \citenamefont {Verstraete}}]{Bultinck2017}%
  \BibitemOpen
  \bibfield  {author} {\bibinfo {author} {\bibfnamefont {N.}~\bibnamefont
  {Bultinck}}, \bibinfo {author} {\bibfnamefont {M.}~\bibnamefont
  {Mari{\"e}n}}, \bibinfo {author} {\bibfnamefont {D.~J.}\ \bibnamefont
  {Williamson}}, \bibinfo {author} {\bibfnamefont {M.~B.}\ \bibnamefont
  {{\c{S}}ahino{\u{g}}lu}}, \bibinfo {author} {\bibfnamefont {J.}~\bibnamefont
  {Haegeman}},\ and\ \bibinfo {author} {\bibfnamefont {F.}~\bibnamefont
  {Verstraete}},\ }\bibfield  {title} {\bibinfo {title} {Anyons and matrix
  product operator algebras},\ }\href
  {https://doi.org/10.1016/j.aop.2017.01.004} {\bibfield  {journal} {\bibinfo
  {journal} {Ann. Phys.}\ }\textbf {\bibinfo {volume} {378}},\ \bibinfo {pages}
  {183} (\bibinfo {year} {2017})},\ \Eprint {https://arxiv.org/abs/1511.08090}
  {arXiv:1511.08090} \BibitemShut {NoStop}%
\bibitem [{\citenamefont {Schuch}\ \emph {et~al.}(2013)\citenamefont {Schuch},
  \citenamefont {Poilblanc}, \citenamefont {Cirac},\ and\ \citenamefont
  {P{\'e}rez-Garc{\'\i}a}}]{Schuch2013}%
  \BibitemOpen
  \bibfield  {author} {\bibinfo {author} {\bibfnamefont {N.}~\bibnamefont
  {Schuch}}, \bibinfo {author} {\bibfnamefont {D.}~\bibnamefont {Poilblanc}},
  \bibinfo {author} {\bibfnamefont {J.~I.}\ \bibnamefont {Cirac}},\ and\
  \bibinfo {author} {\bibfnamefont {D.}~\bibnamefont {P{\'e}rez-Garc{\'\i}a}},\
  }\bibfield  {title} {\bibinfo {title} {Topological order in projected
  entangled-pair states: Transfer operator and boundary {Hamiltonians}},\
  }\href {https://doi.org/10.1103/PhysRevLett.111.090501} {\bibfield  {journal}
  {\bibinfo  {journal} {Phys. Rev. Lett.}\ }\textbf {\bibinfo {volume} {111}},\
  \bibinfo {pages} {090501} (\bibinfo {year} {2013})},\ \Eprint
  {https://arxiv.org/abs/1210.5601} {arXiv:1210.5601} \BibitemShut {NoStop}%
\bibitem [{\citenamefont {Kitaev}(2003)}]{Kitaev2003}%
  \BibitemOpen
  \bibfield  {author} {\bibinfo {author} {\bibfnamefont {A.~Y.}\ \bibnamefont
  {Kitaev}},\ }\bibfield  {title} {\bibinfo {title} {Fault-tolerant quantum
  computation by anyons},\ }\href
  {https://doi.org/10.1016/S0003-4916(02)00018-0} {\bibfield  {journal}
  {\bibinfo  {journal} {Ann. Phys.}\ }\textbf {\bibinfo {volume} {303}},\
  \bibinfo {pages} {2} (\bibinfo {year} {2003})},\ \Eprint
  {https://arxiv.org/abs/quant-ph/9707021} {arXiv:quant-ph/9707021}
  \BibitemShut {NoStop}%
\bibitem [{\citenamefont {Bravyi}\ \emph {et~al.}(2024)\citenamefont {Bravyi},
  \citenamefont {Cross}, \citenamefont {Gambetta}, \citenamefont {Maslov},
  \citenamefont {Rall},\ and\ \citenamefont {Yoder}}]{Bravyi2024}%
  \BibitemOpen
  \bibfield  {author} {\bibinfo {author} {\bibfnamefont {S.}~\bibnamefont
  {Bravyi}}, \bibinfo {author} {\bibfnamefont {A.~W.}\ \bibnamefont {Cross}},
  \bibinfo {author} {\bibfnamefont {J.~M.}\ \bibnamefont {Gambetta}}, \bibinfo
  {author} {\bibfnamefont {D.}~\bibnamefont {Maslov}}, \bibinfo {author}
  {\bibfnamefont {P.}~\bibnamefont {Rall}},\ and\ \bibinfo {author}
  {\bibfnamefont {T.~J.}\ \bibnamefont {Yoder}},\ }\bibfield  {title} {\bibinfo
  {title} {High-threshold and low-overhead fault-tolerant quantum memory},\
  }\href {https://doi.org/10.1038/s41586-024-07107-7} {\bibfield  {journal}
  {\bibinfo  {journal} {Nature}\ }\textbf {\bibinfo {volume} {627}},\ \bibinfo
  {pages} {778} (\bibinfo {year} {2024})},\ \Eprint
  {https://arxiv.org/abs/2308.07915} {arXiv:2308.07915} \BibitemShut {NoStop}%
\bibitem [{\citenamefont {Hanan}(1966)}]{Hanan1966}%
  \BibitemOpen
  \bibfield  {author} {\bibinfo {author} {\bibfnamefont {M.}~\bibnamefont
  {Hanan}},\ }\bibfield  {title} {\bibinfo {title} {On {Steiner}'s problem with
  rectilinear distance},\ }\href {https://doi.org/10.1137/0114025} {\bibfield
  {journal} {\bibinfo  {journal} {SIAM J. Appl. Math.}\ }\textbf {\bibinfo
  {volume} {14}},\ \bibinfo {pages} {255} (\bibinfo {year} {1966})}\BibitemShut
  {NoStop}%
\bibitem [{\citenamefont {Iyer}\ and\ \citenamefont {Poulin}(2015)}]{Iyer2015}%
  \BibitemOpen
  \bibfield  {author} {\bibinfo {author} {\bibfnamefont {P.}~\bibnamefont
  {Iyer}}\ and\ \bibinfo {author} {\bibfnamefont {D.}~\bibnamefont {Poulin}},\
  }\bibfield  {title} {\bibinfo {title} {Hardness of decoding quantum
  stabilizer codes},\ }\href {https://doi.org/10.1109/TIT.2015.2422294}
  {\bibfield  {journal} {\bibinfo  {journal} {IEEE Trans. Inf. Theory}\
  }\textbf {\bibinfo {volume} {61}},\ \bibinfo {pages} {5209} (\bibinfo {year}
  {2015})},\ \Eprint {https://arxiv.org/abs/1310.3235} {arXiv:1310.3235}
  \BibitemShut {NoStop}%
\bibitem [{\citenamefont {Leverrier}\ and\ \citenamefont
  {Urbanke}(2026)}]{Leverrier2026}%
  \BibitemOpen
  \bibfield  {author} {\bibinfo {author} {\bibfnamefont {A.}~\bibnamefont
  {Leverrier}}\ and\ \bibinfo {author} {\bibfnamefont {R.}~\bibnamefont
  {Urbanke}},\ }\href@noop {} {\bibinfo {title} {Approximating optimal decoding
  of quantum {LDPC} codes with narrow frontiers}} (\bibinfo {year} {2026}),\
  \Eprint {https://arxiv.org/abs/2606.20513} {arXiv:2606.20513} \BibitemShut
  {NoStop}%
\bibitem [{\citenamefont {Liu}\ \emph {et~al.}(2026)\citenamefont {Liu},
  \citenamefont {Zeng}, \citenamefont {Wu},\ and\ \citenamefont
  {Lao}}]{Liu2026}%
  \BibitemOpen
  \bibfield  {author} {\bibinfo {author} {\bibfnamefont {Y.}~\bibnamefont
  {Liu}}, \bibinfo {author} {\bibfnamefont {W.}~\bibnamefont {Zeng}}, \bibinfo
  {author} {\bibfnamefont {J.}~\bibnamefont {Wu}},\ and\ \bibinfo {author}
  {\bibfnamefont {L.}~\bibnamefont {Lao}},\ }\href@noop {} {\bibinfo {title}
  {Approximate maximum-likelihood decoding via truncated free energies}}
  (\bibinfo {year} {2026}),\ \Eprint {https://arxiv.org/abs/2609.03928}
  {arXiv:2609.03928} \BibitemShut {NoStop}%
\bibitem [{\citenamefont {Krishnamoorthy}\ \emph {et~al.}(2026)\citenamefont
  {Krishnamoorthy}, \citenamefont {Gerhardt}, \citenamefont {Knaute},
  \citenamefont {Klir}, \citenamefont {Maschek}, \citenamefont {Schulze},
  \citenamefont {Maras}, \citenamefont {Dotterweich}, \citenamefont {Lee},
  \citenamefont {Bauckhage},\ and\ \citenamefont
  {Piatkowski}}]{Krishnamoorthy2026}%
  \BibitemOpen
  \bibfield  {author} {\bibinfo {author} {\bibfnamefont {R.}~\bibnamefont
  {Krishnamoorthy}}, \bibinfo {author} {\bibfnamefont {F.}~\bibnamefont
  {Gerhardt}}, \bibinfo {author} {\bibfnamefont {J.}~\bibnamefont {Knaute}},
  \bibinfo {author} {\bibfnamefont {T.}~\bibnamefont {Klir}}, \bibinfo {author}
  {\bibfnamefont {S.~R.}\ \bibnamefont {Maschek}}, \bibinfo {author}
  {\bibfnamefont {E.}~\bibnamefont {Schulze}}, \bibinfo {author} {\bibfnamefont
  {T.}~\bibnamefont {Maras}}, \bibinfo {author} {\bibfnamefont
  {A.}~\bibnamefont {Dotterweich}}, \bibinfo {author} {\bibfnamefont {L.~K.}\
  \bibnamefont {Lee}}, \bibinfo {author} {\bibfnamefont {C.}~\bibnamefont
  {Bauckhage}},\ and\ \bibinfo {author} {\bibfnamefont {N.}~\bibnamefont
  {Piatkowski}},\ }\href@noop {} {\bibinfo {title} {Certified decoding of
  quantum {LDPC} codes}} (\bibinfo {year} {2026}),\ \Eprint
  {https://arxiv.org/abs/2608.25545} {arXiv:2608.25545} \BibitemShut {NoStop}%
\bibitem [{\citenamefont {{Van den Nest}}\ \emph {et~al.}(2007)\citenamefont
  {{Van den Nest}}, \citenamefont {D{\"u}r},\ and\ \citenamefont
  {Briegel}}]{VandenNest2007}%
  \BibitemOpen
  \bibfield  {author} {\bibinfo {author} {\bibfnamefont {M.}~\bibnamefont {{Van
  den Nest}}}, \bibinfo {author} {\bibfnamefont {W.}~\bibnamefont {D{\"u}r}},\
  and\ \bibinfo {author} {\bibfnamefont {H.~J.}\ \bibnamefont {Briegel}},\
  }\bibfield  {title} {\bibinfo {title} {Classical spin models and the
  quantum-stabilizer formalism},\ }\href
  {https://doi.org/10.1103/PhysRevLett.98.117207} {\bibfield  {journal}
  {\bibinfo  {journal} {Phys. Rev. Lett.}\ }\textbf {\bibinfo {volume} {98}},\
  \bibinfo {pages} {117207} (\bibinfo {year} {2007})},\ \Eprint
  {https://arxiv.org/abs/quant-ph/0610157} {arXiv:quant-ph/0610157}
  \BibitemShut {NoStop}%
\bibitem [{\citenamefont {Panteleev}\ and\ \citenamefont
  {Kalachev}(2021)}]{Panteleev2021}%
  \BibitemOpen
  \bibfield  {author} {\bibinfo {author} {\bibfnamefont {P.}~\bibnamefont
  {Panteleev}}\ and\ \bibinfo {author} {\bibfnamefont {G.}~\bibnamefont
  {Kalachev}},\ }\bibfield  {title} {\bibinfo {title} {Degenerate quantum
  {LDPC} codes with good finite length performance},\ }\href
  {https://doi.org/10.22331/q-2021-11-22-585} {\bibfield  {journal} {\bibinfo
  {journal} {Quantum}\ }\textbf {\bibinfo {volume} {5}},\ \bibinfo {pages}
  {585} (\bibinfo {year} {2021})},\ \Eprint {https://arxiv.org/abs/1904.02703}
  {arXiv:1904.02703} \BibitemShut {NoStop}%
\bibitem [{\citenamefont {Roffe}\ \emph {et~al.}(2020)\citenamefont {Roffe},
  \citenamefont {White}, \citenamefont {Burton},\ and\ \citenamefont
  {Campbell}}]{Roffe2020}%
  \BibitemOpen
  \bibfield  {author} {\bibinfo {author} {\bibfnamefont {J.}~\bibnamefont
  {Roffe}}, \bibinfo {author} {\bibfnamefont {D.~R.}\ \bibnamefont {White}},
  \bibinfo {author} {\bibfnamefont {S.}~\bibnamefont {Burton}},\ and\ \bibinfo
  {author} {\bibfnamefont {E.~T.}\ \bibnamefont {Campbell}},\ }\bibfield
  {title} {\bibinfo {title} {Decoding across the quantum low-density
  parity-check code landscape},\ }\href
  {https://doi.org/10.1103/PhysRevResearch.2.043423} {\bibfield  {journal}
  {\bibinfo  {journal} {Phys. Rev. Research}\ }\textbf {\bibinfo {volume}
  {2}},\ \bibinfo {pages} {043423} (\bibinfo {year} {2020})},\ \Eprint
  {https://arxiv.org/abs/2005.07016} {arXiv:2005.07016} \BibitemShut {NoStop}%
\bibitem [{\citenamefont {Bombin}\ and\ \citenamefont
  {Martin-Delgado}(2006)}]{Bombin2006}%
  \BibitemOpen
  \bibfield  {author} {\bibinfo {author} {\bibfnamefont {H.}~\bibnamefont
  {Bombin}}\ and\ \bibinfo {author} {\bibfnamefont {M.~A.}\ \bibnamefont
  {Martin-Delgado}},\ }\bibfield  {title} {\bibinfo {title} {Topological
  quantum distillation},\ }\href
  {https://doi.org/10.1103/PhysRevLett.97.180501} {\bibfield  {journal}
  {\bibinfo  {journal} {Phys. Rev. Lett.}\ }\textbf {\bibinfo {volume} {97}},\
  \bibinfo {pages} {180501} (\bibinfo {year} {2006})},\ \Eprint
  {https://arxiv.org/abs/quant-ph/0605138} {arXiv:quant-ph/0605138}
  \BibitemShut {NoStop}%
\bibitem [{\citenamefont {Katzgraber}\ \emph {et~al.}(2009)\citenamefont
  {Katzgraber}, \citenamefont {Bombin},\ and\ \citenamefont
  {Martin-Delgado}}]{Katzgraber2009}%
  \BibitemOpen
  \bibfield  {author} {\bibinfo {author} {\bibfnamefont {H.~G.}\ \bibnamefont
  {Katzgraber}}, \bibinfo {author} {\bibfnamefont {H.}~\bibnamefont {Bombin}},\
  and\ \bibinfo {author} {\bibfnamefont {M.~A.}\ \bibnamefont
  {Martin-Delgado}},\ }\bibfield  {title} {\bibinfo {title} {Error threshold
  for color codes and random 3-body {Ising} models},\ }\href
  {https://doi.org/10.1103/PhysRevLett.103.090501} {\bibfield  {journal}
  {\bibinfo  {journal} {Phys. Rev. Lett.}\ }\textbf {\bibinfo {volume} {103}},\
  \bibinfo {pages} {090501} (\bibinfo {year} {2009})},\ \Eprint
  {https://arxiv.org/abs/0902.4845} {arXiv:0902.4845} \BibitemShut {NoStop}%
\bibitem [{\citenamefont {Xu}\ \emph {et~al.}(2026)\citenamefont {Xu},
  \citenamefont {He}, \citenamefont {Wang},\ and\ \citenamefont
  {Gu}}]{RepoNotes}%
  \BibitemOpen
  \bibfield  {author} {\bibinfo {author} {\bibfnamefont {C.}~\bibnamefont
  {Xu}}, \bibinfo {author} {\bibfnamefont {M.}~\bibnamefont {He}}, \bibinfo
  {author} {\bibfnamefont {Y.}~\bibnamefont {Wang}},\ and\ \bibinfo {author}
  {\bibfnamefont {Y.}~\bibnamefont {Gu}},\ }\href@noop {} {\bibinfo {title}
  {bbpeps: {Steiner} {PEPS} and exact maximum-likelihood decoding of bivariate
  bicycle codes}},\ \bibinfo {howpublished}
  {\url{https://github.com/fault-intolerant/bbpeps}} (\bibinfo {year}
  {2026})\BibitemShut {NoStop}%
\bibitem [{\citenamefont {Haah}(2013)}]{Haah2013}%
  \BibitemOpen
  \bibfield  {author} {\bibinfo {author} {\bibfnamefont {J.}~\bibnamefont
  {Haah}},\ }\bibfield  {title} {\bibinfo {title} {Commuting {Pauli}
  {Hamiltonians} as maps between free modules},\ }\href
  {https://doi.org/10.1007/s00220-013-1810-2} {\bibfield  {journal} {\bibinfo
  {journal} {Commun. Math. Phys.}\ }\textbf {\bibinfo {volume} {324}},\
  \bibinfo {pages} {351} (\bibinfo {year} {2013})},\ \Eprint
  {https://arxiv.org/abs/1204.1063} {arXiv:1204.1063} \BibitemShut {NoStop}%
\bibitem [{\citenamefont {Fattal}\ \emph {et~al.}(2004)\citenamefont {Fattal},
  \citenamefont {Cubitt}, \citenamefont {Yamamoto}, \citenamefont {Bravyi},\
  and\ \citenamefont {Chuang}}]{Fattal2004}%
  \BibitemOpen
  \bibfield  {author} {\bibinfo {author} {\bibfnamefont {D.}~\bibnamefont
  {Fattal}}, \bibinfo {author} {\bibfnamefont {T.~S.}\ \bibnamefont {Cubitt}},
  \bibinfo {author} {\bibfnamefont {Y.}~\bibnamefont {Yamamoto}}, \bibinfo
  {author} {\bibfnamefont {S.}~\bibnamefont {Bravyi}},\ and\ \bibinfo {author}
  {\bibfnamefont {I.~L.}\ \bibnamefont {Chuang}},\ }\href@noop {} {\bibinfo
  {title} {Entanglement in the stabilizer formalism}} (\bibinfo {year}
  {2004}),\ \Eprint {https://arxiv.org/abs/quant-ph/0406168}
  {arXiv:quant-ph/0406168} \BibitemShut {NoStop}%
\bibitem [{\citenamefont {Sahay}\ \emph {et~al.}(2026)\citenamefont {Sahay},
  \citenamefont {Williamson},\ and\ \citenamefont {Brown}}]{Sahay2026}%
  \BibitemOpen
  \bibfield  {author} {\bibinfo {author} {\bibfnamefont {K.}~\bibnamefont
  {Sahay}}, \bibinfo {author} {\bibfnamefont {D.~J.}\ \bibnamefont
  {Williamson}},\ and\ \bibinfo {author} {\bibfnamefont {B.~J.}\ \bibnamefont
  {Brown}},\ }\href@noop {} {\bibinfo {title} {A matching decoder for bivariate
  bicycle codes}} (\bibinfo {year} {2026}),\ \Eprint
  {https://arxiv.org/abs/2602.22770} {arXiv:2602.22770} \BibitemShut {NoStop}%
\bibitem [{\citenamefont {Li}\ \emph {et~al.}(2026)\citenamefont {Li},
  \citenamefont {Bartlett}, \citenamefont {Doherty},\ and\ \citenamefont
  {McLauchlan}}]{Li2026sym}%
  \BibitemOpen
  \bibfield  {author} {\bibinfo {author} {\bibfnamefont {A.}~\bibnamefont
  {Li}}, \bibinfo {author} {\bibfnamefont {S.~D.}\ \bibnamefont {Bartlett}},
  \bibinfo {author} {\bibfnamefont {A.~C.}\ \bibnamefont {Doherty}},\ and\
  \bibinfo {author} {\bibfnamefont {C.~K.}\ \bibnamefont {McLauchlan}},\
  }\href@noop {} {\bibinfo {title} {Materialised symmetries of {2D}
  translationally invariant codes}} (\bibinfo {year} {2026}),\ \Eprint
  {https://arxiv.org/abs/2610.06036} {arXiv:2610.06036} \BibitemShut {NoStop}%
\bibitem [{\citenamefont {Chen}\ \emph {et~al.}(2025)\citenamefont {Chen},
  \citenamefont {Liu}, \citenamefont {Zhang}, \citenamefont {Liang},
  \citenamefont {Chen}, \citenamefont {Liu},\ and\ \citenamefont
  {Song}}]{Chen2025}%
  \BibitemOpen
  \bibfield  {author} {\bibinfo {author} {\bibfnamefont {K.}~\bibnamefont
  {Chen}}, \bibinfo {author} {\bibfnamefont {Y.}~\bibnamefont {Liu}}, \bibinfo
  {author} {\bibfnamefont {Y.}~\bibnamefont {Zhang}}, \bibinfo {author}
  {\bibfnamefont {Z.}~\bibnamefont {Liang}}, \bibinfo {author} {\bibfnamefont
  {Y.-A.}\ \bibnamefont {Chen}}, \bibinfo {author} {\bibfnamefont
  {K.}~\bibnamefont {Liu}},\ and\ \bibinfo {author} {\bibfnamefont
  {H.}~\bibnamefont {Song}},\ }\bibfield  {title} {\bibinfo {title} {Anyon
  theory and topological frustration of high-efficiency quantum low-density
  parity-check codes},\ }\href {https://doi.org/10.1103/86j7-cmsw} {\bibfield
  {journal} {\bibinfo  {journal} {Phys. Rev. Lett.}\ }\textbf {\bibinfo
  {volume} {135}},\ \bibinfo {pages} {076603} (\bibinfo {year} {2025})},\
  \Eprint {https://arxiv.org/abs/2503.04699} {arXiv:2503.04699} \BibitemShut
  {NoStop}%
\bibitem [{\citenamefont {Wang}\ \emph {et~al.}(2026)\citenamefont {Wang},
  \citenamefont {Ni}, \citenamefont {He}, \citenamefont {Liu},\ and\
  \citenamefont {Gu}}]{Wang2026}%
  \BibitemOpen
  \bibfield  {author} {\bibinfo {author} {\bibfnamefont {Y.}~\bibnamefont
  {Wang}}, \bibinfo {author} {\bibfnamefont {Z.}~\bibnamefont {Ni}}, \bibinfo
  {author} {\bibfnamefont {M.}~\bibnamefont {He}}, \bibinfo {author}
  {\bibfnamefont {J.}~\bibnamefont {Liu}},\ and\ \bibinfo {author}
  {\bibfnamefont {Y.}~\bibnamefont {Gu}},\ }\href@noop {} {\bibinfo {title}
  {Decoupling {2D} translation-invariant topological {CSS} codes}} (\bibinfo
  {year} {2026}),\ \Eprint {https://arxiv.org/abs/2608.09915}
  {arXiv:2608.09915} \BibitemShut {NoStop}%
\bibitem [{\citenamefont {Atiyah}\ and\ \citenamefont
  {Macdonald}(1969)}]{AtiyahMacdonald1969}%
  \BibitemOpen
  \bibfield  {author} {\bibinfo {author} {\bibfnamefont {M.~F.}\ \bibnamefont
  {Atiyah}}\ and\ \bibinfo {author} {\bibfnamefont {I.~G.}\ \bibnamefont
  {Macdonald}},\ }\href@noop {} {\emph {\bibinfo {title} {Introduction to
  Commutative Algebra}}}\ (\bibinfo  {publisher} {Addison-Wesley},\ \bibinfo
  {address} {Reading, MA},\ \bibinfo {year} {1969})\BibitemShut {NoStop}%
\bibitem [{\citenamefont {He}\ \emph {et~al.}(2026)\citenamefont {He},
  \citenamefont {Wang}, \citenamefont {Song},\ and\ \citenamefont
  {Gu}}]{He2026}%
  \BibitemOpen
  \bibfield  {author} {\bibinfo {author} {\bibfnamefont {M.}~\bibnamefont
  {He}}, \bibinfo {author} {\bibfnamefont {Y.}~\bibnamefont {Wang}}, \bibinfo
  {author} {\bibfnamefont {H.}~\bibnamefont {Song}},\ and\ \bibinfo {author}
  {\bibfnamefont {Y.}~\bibnamefont {Gu}},\ }\href@noop {} {\bibinfo {title}
  {Toric codes all the way down: decoupling translation-invariant topological
  {CSS} codes in higher dimensions}} (\bibinfo {year} {2026}),\ \Eprint
  {https://arxiv.org/abs/2610.40592} {arXiv:2610.40592} \BibitemShut {NoStop}%
\bibitem [{\citenamefont {Chubb}\ and\ \citenamefont
  {Flammia}(2021)}]{Chubb2021b}%
  \BibitemOpen
  \bibfield  {author} {\bibinfo {author} {\bibfnamefont {C.~T.}\ \bibnamefont
  {Chubb}}\ and\ \bibinfo {author} {\bibfnamefont {S.~T.}\ \bibnamefont
  {Flammia}},\ }\bibfield  {title} {\bibinfo {title} {Statistical mechanical
  models for quantum codes with correlated noise},\ }\href
  {https://doi.org/10.4171/AIHPD/105} {\bibfield  {journal} {\bibinfo
  {journal} {Ann. Inst. Henri Poincar{\'e} D}\ }\textbf {\bibinfo {volume}
  {8}},\ \bibinfo {pages} {269} (\bibinfo {year} {2021})},\ \Eprint
  {https://arxiv.org/abs/1809.10704} {arXiv:1809.10704} \BibitemShut {NoStop}%
\bibitem [{\citenamefont {Chubb}(2021)}]{Chubb2021}%
  \BibitemOpen
  \bibfield  {author} {\bibinfo {author} {\bibfnamefont {C.~T.}\ \bibnamefont
  {Chubb}},\ }\href@noop {} {\bibinfo {title} {General tensor network decoding
  of {2D} {Pauli} codes}} (\bibinfo {year} {2021}),\ \Eprint
  {https://arxiv.org/abs/2101.04125} {arXiv:2101.04125} \BibitemShut {NoStop}%
\bibitem [{\citenamefont {Nishimori}(1981)}]{Nishimori1981}%
  \BibitemOpen
  \bibfield  {author} {\bibinfo {author} {\bibfnamefont {H.}~\bibnamefont
  {Nishimori}},\ }\bibfield  {title} {\bibinfo {title} {Internal energy,
  specific heat and correlation function of the bond-random {Ising} model},\
  }\href {https://doi.org/10.1143/PTP.66.1169} {\bibfield  {journal} {\bibinfo
  {journal} {Prog. Theor. Phys.}\ }\textbf {\bibinfo {volume} {66}},\ \bibinfo
  {pages} {1169} (\bibinfo {year} {1981})}\BibitemShut {NoStop}%
\bibitem [{\citenamefont {Dennis}\ \emph {et~al.}(2002)\citenamefont {Dennis},
  \citenamefont {Kitaev}, \citenamefont {Landahl},\ and\ \citenamefont
  {Preskill}}]{Dennis2002}%
  \BibitemOpen
  \bibfield  {author} {\bibinfo {author} {\bibfnamefont {E.}~\bibnamefont
  {Dennis}}, \bibinfo {author} {\bibfnamefont {A.}~\bibnamefont {Kitaev}},
  \bibinfo {author} {\bibfnamefont {A.}~\bibnamefont {Landahl}},\ and\ \bibinfo
  {author} {\bibfnamefont {J.}~\bibnamefont {Preskill}},\ }\bibfield  {title}
  {\bibinfo {title} {Topological quantum memory},\ }\href
  {https://doi.org/10.1063/1.1499754} {\bibfield  {journal} {\bibinfo
  {journal} {J. Math. Phys.}\ }\textbf {\bibinfo {volume} {43}},\ \bibinfo
  {pages} {4452} (\bibinfo {year} {2002})},\ \Eprint
  {https://arxiv.org/abs/quant-ph/0110143} {arXiv:quant-ph/0110143}
  \BibitemShut {NoStop}%
\bibitem [{\citenamefont {Colmenarez}\ \emph {et~al.}(2024)\citenamefont
  {Colmenarez}, \citenamefont {Huang}, \citenamefont {Diehl},\ and\
  \citenamefont {M{\"u}ller}}]{Colmenarez2024}%
  \BibitemOpen
  \bibfield  {author} {\bibinfo {author} {\bibfnamefont {L.}~\bibnamefont
  {Colmenarez}}, \bibinfo {author} {\bibfnamefont {Z.-M.}\ \bibnamefont
  {Huang}}, \bibinfo {author} {\bibfnamefont {S.}~\bibnamefont {Diehl}},\ and\
  \bibinfo {author} {\bibfnamefont {M.}~\bibnamefont {M{\"u}ller}},\ }\bibfield
   {title} {\bibinfo {title} {Accurate optimal quantum error correction
  thresholds from coherent information},\ }\href
  {https://doi.org/10.1103/PhysRevResearch.6.L042014} {\bibfield  {journal}
  {\bibinfo  {journal} {Phys. Rev. Research}\ }\textbf {\bibinfo {volume}
  {6}},\ \bibinfo {pages} {L042014} (\bibinfo {year} {2024})},\ \Eprint
  {https://arxiv.org/abs/2312.06664} {arXiv:2312.06664} \BibitemShut {NoStop}%
\bibitem [{\citenamefont {Fan}\ \emph {et~al.}(2024)\citenamefont {Fan},
  \citenamefont {Bao}, \citenamefont {Altman},\ and\ \citenamefont
  {Vishwanath}}]{Fan2024}%
  \BibitemOpen
  \bibfield  {author} {\bibinfo {author} {\bibfnamefont {R.}~\bibnamefont
  {Fan}}, \bibinfo {author} {\bibfnamefont {Y.}~\bibnamefont {Bao}}, \bibinfo
  {author} {\bibfnamefont {E.}~\bibnamefont {Altman}},\ and\ \bibinfo {author}
  {\bibfnamefont {A.}~\bibnamefont {Vishwanath}},\ }\bibfield  {title}
  {\bibinfo {title} {Diagnostics of mixed-state topological order and breakdown
  of quantum memory},\ }\href {https://doi.org/10.1103/PRXQuantum.5.020343}
  {\bibfield  {journal} {\bibinfo  {journal} {PRX Quantum}\ }\textbf {\bibinfo
  {volume} {5}},\ \bibinfo {pages} {020343} (\bibinfo {year} {2024})},\ \Eprint
  {https://arxiv.org/abs/2301.05689} {arXiv:2301.05689} \BibitemShut {NoStop}%
\bibitem [{\citenamefont {Darmawan}\ and\ \citenamefont
  {Poulin}(2017)}]{Darmawan2017}%
  \BibitemOpen
  \bibfield  {author} {\bibinfo {author} {\bibfnamefont {A.~S.}\ \bibnamefont
  {Darmawan}}\ and\ \bibinfo {author} {\bibfnamefont {D.}~\bibnamefont
  {Poulin}},\ }\bibfield  {title} {\bibinfo {title} {Tensor-network simulations
  of the surface code under realistic noise},\ }\href
  {https://doi.org/10.1103/PhysRevLett.119.040502} {\bibfield  {journal}
  {\bibinfo  {journal} {Phys. Rev. Lett.}\ }\textbf {\bibinfo {volume} {119}},\
  \bibinfo {pages} {040502} (\bibinfo {year} {2017})},\ \Eprint
  {https://arxiv.org/abs/1607.06460} {arXiv:1607.06460} \BibitemShut {NoStop}%
\bibitem [{\citenamefont {Bravyi}\ \emph {et~al.}(2018)\citenamefont {Bravyi},
  \citenamefont {Englbrecht}, \citenamefont {K{\"o}nig},\ and\ \citenamefont
  {Peard}}]{Bravyi2018}%
  \BibitemOpen
  \bibfield  {author} {\bibinfo {author} {\bibfnamefont {S.}~\bibnamefont
  {Bravyi}}, \bibinfo {author} {\bibfnamefont {M.}~\bibnamefont {Englbrecht}},
  \bibinfo {author} {\bibfnamefont {R.}~\bibnamefont {K{\"o}nig}},\ and\
  \bibinfo {author} {\bibfnamefont {N.}~\bibnamefont {Peard}},\ }\bibfield
  {title} {\bibinfo {title} {Correcting coherent errors with surface codes},\
  }\href {https://doi.org/10.1038/s41534-018-0106-y} {\bibfield  {journal}
  {\bibinfo  {journal} {npj Quantum Inf.}\ }\textbf {\bibinfo {volume} {4}},\
  \bibinfo {pages} {55} (\bibinfo {year} {2018})},\ \Eprint
  {https://arxiv.org/abs/1710.02270} {arXiv:1710.02270} \BibitemShut {NoStop}%
\bibitem [{\citenamefont {Schumacher}(1996)}]{Schumacher1996}%
  \BibitemOpen
  \bibfield  {author} {\bibinfo {author} {\bibfnamefont {B.}~\bibnamefont
  {Schumacher}},\ }\bibfield  {title} {\bibinfo {title} {Sending entanglement
  through noisy quantum channels},\ }\href
  {https://doi.org/10.1103/PhysRevA.54.2614} {\bibfield  {journal} {\bibinfo
  {journal} {Phys. Rev. A}\ }\textbf {\bibinfo {volume} {54}},\ \bibinfo
  {pages} {2614} (\bibinfo {year} {1996})}\BibitemShut {NoStop}%
\bibitem [{\citenamefont {Venn}\ \emph {et~al.}(2023)\citenamefont {Venn},
  \citenamefont {Behrends},\ and\ \citenamefont {B{\'e}ri}}]{Venn2023}%
  \BibitemOpen
  \bibfield  {author} {\bibinfo {author} {\bibfnamefont {F.}~\bibnamefont
  {Venn}}, \bibinfo {author} {\bibfnamefont {J.}~\bibnamefont {Behrends}},\
  and\ \bibinfo {author} {\bibfnamefont {B.}~\bibnamefont {B{\'e}ri}},\
  }\bibfield  {title} {\bibinfo {title} {Coherent-error threshold for surface
  codes from majorana delocalization},\ }\href
  {https://doi.org/10.1103/PhysRevLett.131.060603} {\bibfield  {journal}
  {\bibinfo  {journal} {Phys. Rev. Lett.}\ }\textbf {\bibinfo {volume} {131}},\
  \bibinfo {pages} {060603} (\bibinfo {year} {2023})},\ \Eprint
  {https://arxiv.org/abs/2211.00655} {arXiv:2211.00655} \BibitemShut {NoStop}%
\bibitem [{\citenamefont {Tuckett}\ \emph {et~al.}(2019)\citenamefont
  {Tuckett}, \citenamefont {Darmawan}, \citenamefont {Chubb}, \citenamefont
  {Bravyi}, \citenamefont {Bartlett},\ and\ \citenamefont
  {Flammia}}]{Tuckett2019Tailoring}%
  \BibitemOpen
  \bibfield  {author} {\bibinfo {author} {\bibfnamefont {D.~K.}\ \bibnamefont
  {Tuckett}}, \bibinfo {author} {\bibfnamefont {A.~S.}\ \bibnamefont
  {Darmawan}}, \bibinfo {author} {\bibfnamefont {C.~T.}\ \bibnamefont {Chubb}},
  \bibinfo {author} {\bibfnamefont {S.}~\bibnamefont {Bravyi}}, \bibinfo
  {author} {\bibfnamefont {S.~D.}\ \bibnamefont {Bartlett}},\ and\ \bibinfo
  {author} {\bibfnamefont {S.~T.}\ \bibnamefont {Flammia}},\ }\bibfield
  {title} {\bibinfo {title} {Tailoring surface codes for highly biased noise},\
  }\href {https://doi.org/10.1103/PhysRevX.9.041031} {\bibfield  {journal}
  {\bibinfo  {journal} {Phys. Rev. X}\ }\textbf {\bibinfo {volume} {9}},\
  \bibinfo {pages} {041031} (\bibinfo {year} {2019})},\ \Eprint
  {https://arxiv.org/abs/1812.08186} {arXiv:1812.08186 [quant-ph]} \BibitemShut
  {NoStop}%
\bibitem [{\citenamefont {Tuckett}(2020)}]{qecsim}%
  \BibitemOpen
  \bibfield  {author} {\bibinfo {author} {\bibfnamefont {D.~K.}\ \bibnamefont
  {Tuckett}},\ }\emph {\bibinfo {title} {Tailoring surface codes: Improvements
  in quantum error correction with biased noise}},\ \href
  {https://doi.org/10.25910/x8xw-9077} {Ph.D. thesis},\ \bibinfo  {school}
  {University of Sydney} (\bibinfo {year} {2020}),\ \bibinfo {note} {(qecsim:
  \url{https://github.com/qecsim/qecsim})}\BibitemShut {NoStop}%
\end{thebibliography}%

\end{document}